\documentclass[
 10pt,
 twocolumn,
 amsmath,amssymb,
 aps,prd,
 letterpaper,
 superscriptaddress,
 showpacs,showkeys,
 floatfix,
 nofootinbib
]{revtex4-2}

\usepackage{amsmath,amssymb}
\usepackage{graphicx}
\usepackage{xcolor}
\usepackage{hyperref}
\usepackage{bm}
\usepackage{booktabs}
\usepackage{needspace}
\usepackage{orcidlink}

\providecommand{\aap}{A\&A}

\providecommand{\apj}{ApJ}

\providecommand{\apjs}{ApJS}
\providecommand{\jcap}{JCAP}
\providecommand{\mnras}{MNRAS}
\providecommand{\pasp}{PASP}
\providecommand{\physrep}{Phys. Rep.}
\providecommand{\prd}{Phys. Rev. D}
\providecommand{\prl}{Phys. Rev. Lett.}

\begin{document}

\title{Cosmology with Accurate Kappa Reconstruction Algorithm (AKRA) Mass Maps. I.\texorpdfstring{\\}{ }\texorpdfstring{ACT DR6 $\times$ DES Y3}{ACT DR6 x DES Y3} Lensing Convergence Cross-Correlation}


\author{Yuan Shi\,\orcidlink{0000-0001-8233-3703}}
\email{yshi10@shao.ac.cn}
\affiliation{Shanghai Astronomical Observatory (SHAO), Nandan Road 80, Shanghai, China}
\affiliation{State Key Laboratory of Dark Matter Physics, School of Physics and Astronomy, Shanghai Jiao Tong University, Shanghai 200240, China}
\affiliation{Key Laboratory for Particle Astrophysics and Cosmology (MOE) / Shanghai Key Laboratory for Particle Physics and Cosmology, China}

\author{Huanyuan Shan\, \orcidlink{0000-0001-8534-837X}}
\email{hyshan@shao.ac.cn}
\affiliation{Shanghai Astronomical Observatory (SHAO), Nandan Road 80, Shanghai, China}

\author{Zhao Chen\, \orcidlink{0000-0002-2183-9863}}
\email{chyiru@sjtu.edu.cn}
\affiliation{State Key Laboratory of Dark Matter Physics, School of Physics and Astronomy, Shanghai Jiao Tong University, Shanghai 200240, China}
\affiliation{Key Laboratory for Particle Astrophysics and Cosmology (MOE) / Shanghai Key Laboratory for Particle Physics and Cosmology, China}

\author{Pengjie~Zhang\, \orcidlink{0000-0003-2632-9915}}
\email{zhangpj@sjtu.edu.cn}
\affiliation{State Key Laboratory of Dark Matter Physics, School of Physics and Astronomy, Shanghai Jiao Tong University, Shanghai 200240, China}
\affiliation{Key Laboratory for Particle Astrophysics and Cosmology (MOE) / Shanghai Key Laboratory for Particle Physics and Cosmology, China}
\affiliation{Division of Astronomy and Astrophysics, Tsung-Dao Lee Institute, Shanghai Jiao Tong University, Shanghai, 200240, China}

\author{\texorpdfstring{\linebreak}{}Jian Qin\, \orcidlink{0000-0003-0406-539X}}
\affiliation{Center for Astronomy and Space Sciences, China Three Gorges University, Yichang 443000, People's Republic of China}
\affiliation{College of Mathematics and Physics, China Three Gorges University, Yichang 443000, People's Republic of China}

\author{Ji Yao\, \orcidlink{0000-0002-7336-2796}}
\affiliation{Shanghai Astronomical Observatory (SHAO), Nandan Road 80, Shanghai, China}

\author{Li Cui\,\orcidlink{0009-0007-6825-4890}}
\affiliation{State Key Laboratory of Dark Matter Physics, School of Physics and Astronomy, Shanghai Jiao Tong University, Shanghai 200240, China}
\affiliation{Key Laboratory for Particle Astrophysics and Cosmology (MOE) / Shanghai Key Laboratory for Particle Physics and Cosmology, China}

\author{Yu Yu\,\orcidlink{0000-0002-9359-7170}}
\affiliation{State Key Laboratory of Dark Matter Physics, School of Physics and Astronomy, Shanghai Jiao Tong University, Shanghai 200240, China}
\affiliation{Key Laboratory for Particle Astrophysics and Cosmology (MOE) / Shanghai Key Laboratory for Particle Physics and Cosmology, China}

\begin{abstract}
    Gravitational lensing of the cosmic microwave background (CMB) and of distant galaxies yields overlapping line-of-sight projections of the intervening matter distribution.
    We present the first curved-sky cross-power spectra of spin-0 convergence between Atacama Cosmology Telescope Data Release~6 (ACT DR6) CMB lensing and Dark Energy Survey Year~3 (DES Y3) weak lensing.
    Using the Accurate Kappa Reconstruction Algorithm (AKRA~3.0), we reconstruct optimal, prior-free weak-lensing convergence maps in four tomographic bins from DES Y3, sharing a weighted overlap of up to $3741\,\mathrm{deg}^2$ with the ACT DR6 CMB lensing convergence map.
    In our baseline analysis ($30\le\ell<1830$), using a joint covariance from 200 inverse-Gaussianization mocks, we measure a gravitational lensing amplitude of $A_{\mathrm{cross}}=1.006\pm0.056$ relative to \textit{Planck} 2018 at fixed intrinsic-alignment amplitude $A_{\mathrm{IA}}=0.35$ and DES Y3 prior-mean calibration, corresponding to a $17.1\sigma$ detection ($14.8\sigma$ against zero signal without a spectral template).
    In flat $\Lambda\mathrm{CDM}$, jointly fitting $\Omega_{\mathrm{m}}$, $S_8\equiv\sigma_8(\Omega_{\mathrm{m}}/0.3)^{0.5}$, and ten galaxy-lensing nuisance parameters yields our primary constraint of $S_8=0.825\pm0.039$ ($4.7\%$ precision) and $\Omega_{\mathrm{m}}=0.288^{+0.093}_{-0.074}$, in agreement with \textit{Planck} 2018, ACT DR6 lensing, and DES Y3 $3\times2\mathrm{pt}$.
    The constraint is consistent across redshift splits and shifts by less than $0.4\sigma$ under alternative nonlinear matter models, covariances, scale cuts, or binning schemes, whereas fixing the intrinsic-alignment amplitude reduces $\sigma(S_8)$ by $38\%$ (to $0.024$), showing that tidal galaxy alignment limits the clustering constraint.
    Building on these cosmological results, convergence maps from AKRA serve as a scalar bridge for subsequent studies in this series, including joint $n\times2\mathrm{pt}$ analyses, higher-order non-Gaussian statistics, tests of gravity via the $E_G$ statistic, and broader multi-probe cross-correlations.
\end{abstract}
\maketitle

\section{Introduction}
\label{sec:introduction}

Intervening gravitational potentials deflect light from distant sources, making gravitational lensing a direct tracer of the total matter distribution \citep{Bartelmann2001,Schneider2003}. Three complementary observables probe this matter distribution through different redshift kernels. Cosmic microwave background (CMB) lensing reconstructs the projected mass field from lensing-induced mode coupling in CMB temperature and polarization \citep{HuOkamoto2002,LewisChallinor2006}. Cosmic shear measures coherent distortions of background galaxy shapes \citep{HoekstraJain2008,Kilbinger2015}, whereas cosmic magnification alters source fluxes, apparent sizes, and observed number densities \citep{Broadhurst1995,Scranton2005}.
Recent surveys have driven substantial advances in all three channels. In CMB lensing, \textit{Planck} 2018 and the Atacama Cosmology Telescope Data Release~6 (ACT DR6) measured the lensing power spectrum at roughly $40\sigma$ and $43\sigma$, respectively \citep{Planck2018Lensing,ACTDR6Power}, while a joint analysis of ACT, the South Pole Telescope (SPT), and \textit{Planck} has pushed the detection significance to $61\sigma$ \citep{CMBLensing61}.
In cosmic shear, the Dark Energy Survey Year~6 (DES Y6) reaches a total signal-to-noise ratio (S/N) of $83$, up from $40$ in DES Y3, prior to small-scale cosmological cuts \citep{DESY6Shapes,DESY6CosmicShear}. 
For cosmic magnification, galaxy-count lensing reconstruction \citep{Qin2024,Qin2025a} and magnification-response-based sample selection \citep{AlarconSanchez2026} offer promising avenues for competitive cosmological constraints, with accurate calibration of the magnification response playing a crucial role \citep{Qin2025b}. 
As statistical errors shrink, realizing the full potential of lensing requires both multi-probe combinations to control systematics and accurate, unbiased mass maps for tomographic cosmology \citep{Castro2005}.

Cross-correlating CMB lensing with galaxy weak lensing combines two tracers of the same foreground matter field with independent instrumental systematics and complementary redshift sensitivity. Uncorrelated noise and additive instrumental contaminants enter only the covariance without biasing the mean cross-spectrum, while remaining astrophysical and calibration systematics are modeled or mitigated. Over their overlapping redshift range, the tomographic cross-spectra probe structure growth independently of galaxy bias and constrain $S_8 \equiv \sigma_8(\Omega_{\mathrm m}/0.3)^{0.5}$ in flat $\Lambda\mathrm{CDM}$ \citep{Hand2015,Omori2019,Chang2023}. Under a fixed cosmology, the same cross-correlation can also calibrate multiplicative shear bias \citep{Vallinotto2012,Das2013,Schaan2017}.

Following the initial flat-sky ACT $\times$ CS82 measurement \citep{Hand2015}, CMB--galaxy lensing analyses have cross-correlated the spin-0 CMB lensing convergence $\kappa_{\mathrm{CMB}}$ with spin-2 galaxy shear along two main routes. Real-space analyses use tangential-shear correlation functions, as in SPT + \textit{Planck} $\times$ DES Y1/Y3 \citep{Omori2019,Chang2023}, 
whereas harmonic-space analyses compute angular cross-power spectra between $\kappa_{\mathrm{CMB}}$ and masked shear $E$ modes, including SPT $\times$ DES SV and \textit{Planck} $\times$ DES SV \citep{Kirk2016}, ACT DR4 + \textit{Planck} with KiDS-1000 \citep{Robertson2021} and DES Y3 \citep{Shaikh2024}, and SPT-3G D1 $\times$ DES Y3 \citep{Ouellette2026}. Unlike correlation functions, which mix broad multipole ranges at a single angular separation, harmonic bandpowers allow direct multipole selection, though earlier ACT harmonic analyses were limited by small overlapping footprints \citep{Robertson2021,Shaikh2024}. More fundamentally, cross-correlating directly with masked shear $E$ modes is suboptimal and incurs information loss on realistic footprints. Because irregular boundaries and small-scale masked holes break full-sky orthogonality, observed spin-2 shear decomposes into pure-$E$, pure-$B$, and ambiguous modes sensitive to both $E$ and $B$ harmonics \citep{Bunn2003}. Cut-sky spin-2 $E$-mode transforms scatter ambiguous-mode lensing signal into the masked $B$ channel and apply suboptimal weighting under inhomogeneous shape noise, while pure-$E$ and pure-$B$ projections reject the ambiguous modes to prevent cross-contamination \citep{Bunn2003,BunnWandelt2017}. Even when the measured $\kappa_{\mathrm{CMB}} \times B$-mode cross-spectrum is consistent with zero, parity cancellation in the mean masks this underlying leakage and mode mixing, so a null $B$-mode cross-spectrum does not imply lossless information recovery.

Reconstructing the spin-0 weak-lensing convergence ($\kappa$) map directly from unsmoothed shear places both observables on a common scalar basis. Classical Kaiser--Squires inversion suffers from mask-edge biases, $E/B$ leakage, and information loss when restricted to the observed footprint or applied under inhomogeneous noise \citep{Jeffrey2021}. Prior-based methods, such as Wiener filtering, sparsity regularization, Bayesian MAP reconstruction, and deep-learning approaches, suppress noise by imposing an assumed power-spectrum or morphological prior, which can attenuate signal amplitudes and alter non-Gaussian map statistics. The Accurate Kappa Reconstruction Algorithm (AKRA) addresses these limitations by formulating masked mass mapping as a linear inverse problem that incorporates the exact curved-sky shear-to-convergence relation, survey-mask coupling, and inhomogeneous pixel-noise covariance \citep{AKRA1,AKRA2,AKRA3}. In the unregularized limit, the inverse-variance-weighted normal equations yield the best linear unbiased estimator of the observable convergence modes.\footnote{For $\mathbf{y}=\mathbf{A}\mathbf{x}+\mathbf{n}$ with fixed $\mathbf{A}$, zero-mean noise, and fixed covariance $\mathbf{N}>0$, define $\mathbf{H}=\mathbf{A}^\dagger\mathbf{N}^{-1}\mathbf{A}$ and $\mathbf{t}=\mathbf{A}^\dagger\mathbf{N}^{-1}\mathbf{y}$. The unregularized estimate $\hat{\mathbf{x}}_0=\mathbf{H}^+\mathbf{t}=\mathbf{L}_0\mathbf{y}$ has response $\mathbf{P}=\mathbf{H}^+\mathbf{H}$ and covariance $\mathbf{H}^+$, where $(\cdot)^+$ denotes the Moore--Penrose pseudoinverse. Since $\ker(\mathbf{H})=\ker(\mathbf{A})$, any $\mathbf{L}$ unbiased on $\mathrm{range}(\mathbf{H})$ obeys $\mathbf{L}\mathbf{A}=\mathbf{P}$. Setting $\bm{\Delta}=\mathbf{L}-\mathbf{L}_0$ gives $\bm{\Delta}\mathbf{A}=\mathbf{0}$ and $\bm{\Delta}\mathbf{N}\mathbf{L}_0^\dagger=\mathbf{0}$. The covariance excess is therefore $\bm{\Delta}\mathbf{N}\bm{\Delta}^\dagger\ge0$, with equality only for $\mathbf{L}=\mathbf{L}_0$. For Gaussian noise, the normal equations give $\mathbf{A}^\dagger\mathbf{N}^{-1}\mathbf{r}_\perp=\mathbf{0}$ for $\mathbf{r}_\perp=\mathbf{y}-\mathbf{A}\hat{\mathbf{x}}_0$. The weighted squared residual then splits into $(\hat{\mathbf{x}}_0-\mathbf{x})^\dagger\mathbf{H}(\hat{\mathbf{x}}_0-\mathbf{x})$ and $\mathbf{r}_\perp^\dagger\mathbf{N}^{-1}\mathbf{r}_\perp$. The log-likelihood ratio for two data vectors is independent of $\mathbf{x}$ exactly when their $\mathbf{t}$ values agree, since both values lie in $\mathrm{range}(\mathbf{H})$. Because $\mathbf{t}=\mathbf{H}\hat{\mathbf{x}}_0$, the map is minimal sufficient and preserves the Fisher matrix $\mathbf{H}$ on the observable subspace.}
With Gaussian pixel noise of fixed covariance, the unregularized map is a maximum-likelihood solution and a minimal sufficient statistic for the observable convergence modes. Our forward model fits the $E$ and $B$ components jointly (Section~\ref{sec:akra_maps}). In ambiguous cut-sky modes, the data constrain their combined shear contribution \citep{Bunn2003}. The unregularized residual is orthogonal to the joint $E/B$ signal space in the inverse-noise metric. In practice, a minimal isotropic regularization stabilizes poorly constrained modes outside or along the survey boundary while preserving a near-unit signal response within the observed footprint \citep{AKRA3}.

The AKRA framework rests on an established methodological and computational foundation. The prior-free linear inversion was first developed on the flat sky in AKRA~1.0 \citep{AKRA1}, generalized to exact spin-weighted spherical harmonics on the curved sky in AKRA~2.0 \citep{AKRA2}, and validated on Hyper Suprime-Cam Year~1 \citep[HSC Y1,][]{AKRA_HSC}. Earlier implementations assembled and inverted the normal-equation matrix explicitly, scaling as $\mathcal{O}(N^2)$ in memory and $\mathcal{O}(N^3)$ in cost and requiring split-scale approximations on wide fields. AKRA~3.0 \citep{AKRA3} removes this bottleneck by recasting the normal equations as a matrix-free linear operator evaluated via fast spherical harmonic transforms and solved with a preconditioned conjugate-gradient algorithm. This reduces memory to $\mathcal{O}(N)$ and cost to $\mathcal{O}(N_{\mathrm{iter}}N^{3/2})$, enabling high-resolution curved-sky mass mapping across wide DES Y3 footprints and scaling to Stage-IV surveys including Rubin Observatory LSST \citep{LSST2009,Ivezi2019}, \textit{Euclid} \citep{Euclid2024}, \textit{Roman} \citep{Spergel2015}, and CSST \citep{Gong2019,Zhan2021}.

Building on this foundation, this paper is the first in a series on cosmology with AKRA mass maps, reconstructing four curved-sky tomographic weak-lensing convergence maps from the public DES Y3 shear catalogue \citep{Gatti2021} with AKRA~3.0 and cross-correlating them with the ACT DR6 CMB lensing convergence map \citep{Madhavacheril2024}. First, ACT DR6 expands the weighted overlap to $3741\,\mathrm{deg}^2$, about eight times that of ACT DR4 $\times$ DES Y3 \citep{Shaikh2024}, with the wide spherical geometry treated consistently across both maps. Second, working in a common spin-0 basis yields both the tomographic signal spectra $C_\ell^{\kappa_{\mathrm{CMB}}\kappa_{E,i}}$ (denoted $C_\ell^{ci}$ below) and parity-odd null spectra from $\kappa_{B,i}$ on the same footprint, with unbiased cross-spectrum recovery verified end-to-end on 200 correlated mocks prior to cosmological inference. Third, establishing cosmology-grade two-point inference on these prior-free mass maps sets the methodological benchmark for subsequent studies in this series, spanning joint $n\times2\mathrm{pt}$ analyses \citep{Abbott2023}, higher-order and field-level non-Gaussian statistics \citep{Fan2010,Shan2018,Zhou2024,Zeghal2025}, tests of gravity via the $E_G$ statistic \citep{Zhang2007}, and broader multi-probe cross-correlations \citep{Eifler2024}.

This paper is structured as follows. Section~\ref{sec:theory} formulates the lensing kernels, angular cross-power spectrum, and systematic nuisance model. Section~\ref{sec:data} describes the ACT DR6 and DES Y3 data sets, curved-sky weak-lensing convergence reconstruction with AKRA~3.0, and survey windows. Section~\ref{sec:method} details the harmonic-space bandpower estimator, covariance estimation, fixed-cosmology $(A_{\mathrm{cross}},A_{\mathrm{IA}})$ amplitude inference, and emulator-accelerated cosmological inference. Section~\ref{sec:results} presents the tomographic cross-spectra, $B$-mode null tests and fixed-IA lensing amplitude, joint $(A_{\mathrm{cross}},A_{\mathrm{IA}})$ constraints, flat-$\Lambda\mathrm{CDM}$ constraints, robustness tests, and external comparisons. Section~\ref{sec:conclusions} summarizes our conclusions and outlook, while Appendices~\ref{app:reconstruction} and~\ref{app:covariance} provide end-to-end mock validation and covariance diagnostics, respectively.

\section{Theoretical Background}
\label{sec:theory}

\subsection{Lensing Convergence and Radial Kernels}
\label{sec:kernels}

Both weak-lensing convergence $\kappa_{\mathrm{gal}}$ and CMB lensing convergence $\kappa_{\mathrm{CMB}}$ are two-dimensional projections of the same three-dimensional matter overdensity field $\delta_{\mathrm{m}}$, weighted along the line of sight by different radial kernels \citep{Bartelmann2001,LewisChallinor2006}. In a spatially flat Friedmann--Lema\^{i}tre--Robertson--Walker (FLRW) universe, the Born approximation and the subhorizon Poisson equation give the leading-order convergence along sky direction $\hat{\mathbf{n}}$ as
\begin{equation}
\begin{split}
 \kappa(\hat{\mathbf{n}}) &\simeq \int_0^{\chi_{\max}} d\chi\, W(\chi)\,
 \delta_{\mathrm{m}}\bigl(\chi\hat{\mathbf{n}}, z(\chi)\bigr) \\
 &= \int_0^{z_{\max}} dz\, W(z)\,
 \delta_{\mathrm{m}}\bigl(\chi(z)\hat{\mathbf{n}}, z\bigr),
\end{split}
\label{eq:kappa_proj}
\end{equation}
where $\chi(z) = \int_0^z c\,dz'/H(z')$ is the comoving radial distance, $c$ is the speed of light, and $H(z)$ is the Hubble expansion rate. Here $W(\chi)$ has dimensions of inverse length, and the transformation $d\chi = [c/H(z)]\,dz$ defines the dimensionless redshift-space kernel $W(z) = [c/H(z)]\,W(\chi)$.

For source galaxies in tomographic bin $i$ with normalized redshift distribution $n_i(z)$, the radial lensing kernel is
\begin{equation}
 W_i(\chi) = \frac{3\Omega_{\mathrm{m}} H_0^2}{2c^2}(1+z)\chi
 \int_z^\infty dz'\, n_i(z') \left(1 - \frac{\chi}{\chi(z')}\right),
 \label{eq:W_gal}
\end{equation}
where $z = z(\chi)$, $\Omega_{\mathrm{m}}$ is the present-day total matter density parameter, and $H_0$ is the Hubble constant. Treating the CMB last-scattering surface as a single source plane at $z_* = 1089$ with comoving distance $\chi_* = \chi(z_*)$ corresponds to $n_i(z') = \delta_{\mathrm{D}}(z' - z_*)$, giving
\begin{equation}
 W_{\mathrm{CMB}}(\chi) = \frac{3\Omega_{\mathrm{m}} H_0^2}{2c^2}
 (1+z)\chi\left(1 - \frac{\chi}{\chi_*}\right)
 \label{eq:W_cmb}
\end{equation}
for $0 < \chi < \chi_*$, and $W_{\mathrm{CMB}}(\chi) = 0$ otherwise.

In practice, the two scalar convergence fields are reconstructed from different observables. Optical imaging surveys measure galaxy ellipticities to estimate the spin-2 cosmic shear $\gamma(\hat{\mathbf{n}}) = \gamma_1(\hat{\mathbf{n}}) + i\gamma_2(\hat{\mathbf{n}})$. Expanding $\gamma_1 \pm i\gamma_2$ in spin-2 spherical harmonics ${}_{\pm 2}Y_{\ell m}(\hat{\mathbf{n}})$ yields parity-even ($E$-mode) and parity-odd ($B$-mode) harmonic coefficients $\gamma_{\ell m}^{E,B}$, which relate to the spin-0 convergence harmonics on the curved sky via \citep{Castro2005}
\begin{equation}
 \kappa_{\ell m}^{E,B} =
 -\sqrt{\frac{\ell(\ell+1)}{(\ell-1)(\ell+2)}}\,
 \gamma_{\ell m}^{E,B}, \qquad \ell \ge 2.
 \label{eq:kappa_from_gamma}
\end{equation}
At leading order, scalar gravitational potentials generate purely parity-even $E$ modes ($\kappa_{\ell m}^B = 0$), whereas higher-order lensing, shape noise, observational systematics, and mask-induced mode mixing can contribute to the $B$ component. Reconstructing masked curved-sky weak-lensing convergence maps with AKRA~3.0 (Section~\ref{sec:akra_maps}) therefore yields spin-0 $E$-mode maps for cosmological inference and $B$-mode maps for parity-odd null tests. By contrast, the spin-0 CMB lensing convergence is reconstructed directly from lensing-induced mode coupling in CMB temperature and polarization maps \citep{HuOkamoto2002,LewisChallinor2006}. Together, ACT DR6 and AKRA~3.0 place both tracers on a common scalar basis on the sphere, where higher convergence traces larger lensing-weighted projected matter densities.

\begin{figure}[t]
    \centering
    \includegraphics[width=0.97\columnwidth]{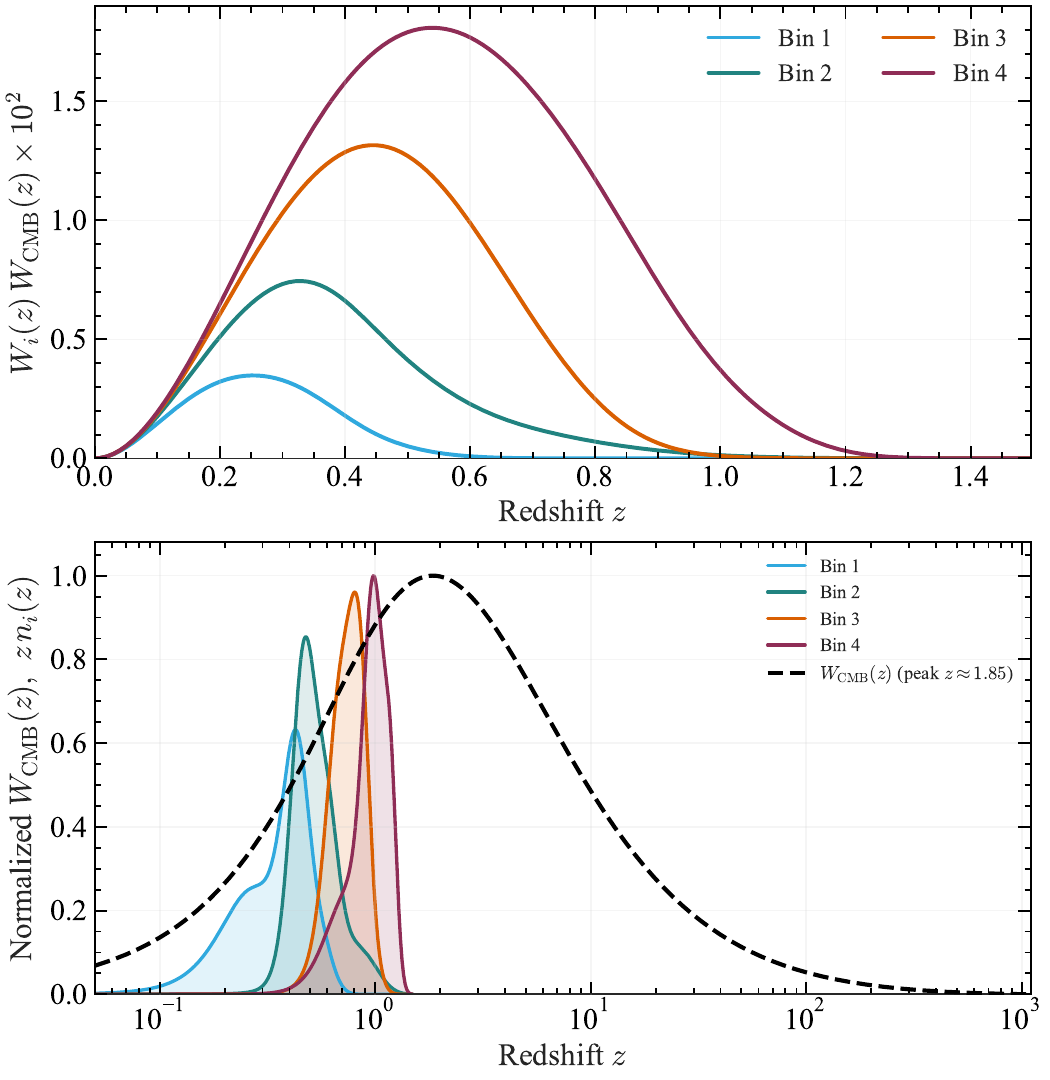}
    \caption{Redshift sensitivity of the ACT DR6 $\times$ DES Y3 lensing cross-correlation in the fiducial cosmology. The upper panel shows the kernel product $10^2 W_i(z)W_{\mathrm{CMB}}(z)$ for the four DES Y3 tomographic bins, where $W_X(z) = [c/H(z)]W_X(\chi)$. The lower panel compares $W_{\mathrm{CMB}}(z)$ (normalized to its peak at $z \simeq 1.85$) with the fiducial source distributions $z\,n_i^{\mathrm{cal}}(z)$ (normalized to their common maximum).}
    \label{fig:kernels}
\end{figure}

Figure~\ref{fig:kernels} shows the geometric overlap of the dimensionless kernels $W_i(z)$ and $W_{\mathrm{CMB}}(z)$. Although $W_{\mathrm{CMB}}(z)$ peaks broadly near $z \simeq 1.85$, multiplying by $W_i(z)$ weights the foreground matter shared by both tracers toward intermediate redshifts ($z \sim 0.3\text{--}1$), bridging the epochs probed by optical cosmic shear and the CMB lensing auto-spectrum. (In the angular cross-spectrum, each redshift is additionally weighted by $H(z)/[c\chi^2(z)]$ and the matter power spectrum; Section~\ref{sec:cl_theory}.) Placing source galaxies at higher redshift increases both their lensing efficiency at a given foreground distance and the path length over which $W_i(z)$ overlaps $W_{\mathrm{CMB}}(z)$. From Bin~1 to Bin~4, the peak of $W_i(z)W_{\mathrm{CMB}}(z)$ increases by a factor of $5$ and the overlap broadens toward higher redshift. Bins~3 and~4 therefore carry the strongest cross-correlation signal and dominate the overall S/N and cosmological constraining power. 


\subsection{Angular Cross-Power Spectrum and Parameterization}
\label{sec:cl_theory}

We denote the ACT DR6 CMB lensing convergence by field index $c$ and the four DES Y3 tomographic source bins by $i \in \{1,2,3,4\}$, writing the reconstructed parity-even and parity-odd weak-lensing convergence maps as $\widehat{\kappa}_{E,i}$ and $\widehat{\kappa}_{B,i}$. For the gravitational lensing component $G_i$ in bin $i$, statistical isotropy on the full sky defines the angular cross-power spectrum $C_\ell^{cG_i}$ through
\begin{equation}
 \langle \kappa_{\ell m}^c \kappa_{\ell' m'}^{G_i*} \rangle
 = \delta_{\ell\ell'}\delta_{mm'} C_\ell^{cG_i}.
 \label{eq:cl_definition}
\end{equation}
Because both tracers respond directly to total matter perturbations, $C_\ell^{cG_i}$ is independent of galaxy bias.

Physically, the broad radial lensing kernels act as a low-pass filter on line-of-sight Fourier modes, suppressing modes with $|k_\parallel| \gg 1/\Delta\chi$ (where $\Delta\chi$ is the characteristic kernel width) through line-of-sight cancellation. The cross-correlation is therefore dominated by transverse fluctuations with $|k_\parallel| \ll k_\perp$, so that the three-dimensional wavenumber reduces to $k \approx k_\perp = \nu/\chi(z)$ with $\nu = \ell + 1/2$. Under this extended Limber approximation \citep{Limber1953,Kaiser1992,LoVerde2008}, the gravitational cross-spectrum is
\begin{equation}
\begin{split}
 C_\ell^{cG_i} &\simeq \int_0^{\chi_*} \frac{d\chi}{\chi^2}\,
 W_{\mathrm{CMB}}(\chi) W_i(\chi)\,
 P_{\mathrm{m}}\!\left(\frac{\nu}{\chi}, z\right) \\
 &= \int_0^{z_*} dz\, \frac{H(z)}{c\chi^2(z)}\,
 W_{\mathrm{CMB}}(z) W_i(z)\,
 P_{\mathrm{m}}\!\left(\frac{\nu}{\chi(z)}, z\right),
\end{split}
\label{eq:cl_limber}
\end{equation}
where $P_{\mathrm{m}}(k,z)$ is the nonlinear three-dimensional total matter power spectrum, evaluated with the Core Cosmology Library (\textsc{CCL}; \citealt{Chisari2019}). At fixed multipole $\ell$, a nearer lens projects onto a larger transverse wavenumber $k_\perp = \nu/\chi(z)$, so each source bin measures a distinct weighted integral over lens redshift and physical scale. This relation also motivates our multipole selection: excluding $\ell < 30$ removes large angular scales affected by the finite survey footprint, CMB lensing mean-field residuals, and departures from the Limber approximation (where $k_\perp$ approaches $1/\Delta\chi$). At high $\ell$, because each kernel spans a broad range of lens distances, a common upper multipole cut does not correspond to a single physical wavenumber; lower-redshift bins weight smaller distances (larger $k_\perp$) more heavily and are therefore more sensitive to nonlinear clustering and baryonic feedback. Even for the signal-dominating Bins~3 and~4 (with effective lens distances $\chi_{\mathrm{eff}} \simeq 1.86$ and $2.31\,\mathrm{Gpc}$, or $z_{\mathrm{eff}} \simeq 0.47$ and $0.61$; Figure~\ref{fig:pipeline}), our baseline limit $\ell = 1830$ reaches $k_\perp \simeq 0.98$ and $0.79\,\mathrm{Mpc}^{-1}$, whereas the conservative cut $\ell = 1000$ restricts these characteristic scales to $k_\perp \simeq 0.54$ and $0.43\,\mathrm{Mpc}^{-1}$, motivating our small-scale cut and nonlinear-modeling tests in Section~\ref{sec:robustness}.

In flat $\Lambda\mathrm{CDM}$, $\Omega_{\mathrm{m}}$ enters both the lensing kernels and $P_{\mathrm{m}}(k,z)$, while the present-day linear fluctuation amplitude $\sigma_8$ (in spheres of radius $8\,h^{-1}\mathrm{Mpc}$, with $h = H_0/[100\,\mathrm{km\,s^{-1}\,Mpc^{-1}}]$) scales $P_{\mathrm{m}}(k,z)$. Because $\Omega_{\mathrm{m}}$ and $\sigma_8$ are partially degenerate in the cross-spectrum amplitude, we report our clustering constraint using the parameter introduced in Section~\ref{sec:introduction},
\begin{equation}
 S_8 \equiv \sigma_8 \left(\frac{\Omega_{\mathrm{m}}}{0.3}\right)^{0.5}.
 \label{eq:s8_def}
\end{equation}
To test overall consistency with the fiducial \textit{Planck} 2018 cosmology \citep{Planck2020} at fixed spectral shape before varying $(\Omega_{\mathrm{m}}, S_8)$, we also evaluate a fixed-cosmology gravitational lensing amplitude $A_{\mathrm{cross}}$ scaling the gravitational component $C_\ell^{cG_i}$ (formulated in bandpower space in Section~\ref{sec:likelihood_across}).

\subsection{Astrophysical and Observational Systematics}
\label{sec:systematics_theory}

Beyond the purely gravitational signal $C_\ell^{cG_i}$, the measured cross-power spectrum depends on three primary galaxy-side systematics: photometric-redshift uncertainties, intrinsic galaxy alignments, and residual multiplicative shear biases.

Photometric-redshift errors shift the inferred source distances and alter both the lensing efficiency kernel in Equation~\eqref{eq:W_gal} and the intrinsic-alignment kernel below. Following \citet{Shaikh2024}, we parameterize the leading uncertainty in each bin by a mean-redshift shift $\Delta z_i$ applied to the fiducial distribution $n_i^{\mathrm{cal}}(z)$, interpolated and renormalized on $z \ge 0$:
\begin{equation}
 n_i^{\Delta}(z) =
 \frac{n_i^{\mathrm{cal}}(z + \Delta z_i)}
 {\int_0^\infty du\, n_i^{\mathrm{cal}}(u + \Delta z_i)},
 \qquad z \ge 0,
 \label{eq:dz_shift}
\end{equation}
where a positive $\Delta z_i$ shifts the source distribution toward lower redshift. The shifted distribution $n_i^{\Delta}(z)$ replaces $n_i(z)$ in both kernels and is constrained by Gaussian priors from DES Y3 redshift calibration \citep{Myles2021,Cordero2022}.

Two components of galaxy ellipticity correlate with $\kappa_{\mathrm{CMB}}$: gravitational shear $G_i$ and intrinsic alignment (IA) $I_i$ \citep{HirataSeljak2004,HallTaylor2014,Troxel2015}. Because CMB lensing has no intrinsic galaxy-shape component, no intrinsic--intrinsic (II) term enters; the cross-spectrum decomposes into $C_\ell^{cG_i} + C_\ell^{cI_i}$, where the gravitational--intrinsic (GI) term $C_\ell^{cI_i}$ arises from matter structures that both lens CMB photons and tidally align source galaxies at their own redshifts. We model this contribution with the nonlinear alignment (NLA) prescription of \citet{BridleKing2007}, which uses the nonlinear matter power spectrum in $P_{\delta I}(k,z) = F_{\mathrm{IA}}(z)P_{\mathrm{m}}(k,z)$. Following \citet{Secco2022,Shaikh2024}, we use the two-parameter form
\begin{equation}
 F_{\mathrm{IA}}(z) = -A_{\mathrm{IA}} C_1 \rho_{\mathrm{crit},0}
 \frac{\Omega_{\mathrm{m}}}{D(z)}
 \left(\frac{1+z}{1+z_0}\right)^{\eta_{\mathrm{IA}}},
 \label{eq:nla_amp}
\end{equation}
where $D(z)$ is the linear growth factor normalized to $D(0)=1$, $C_1\rho_{\mathrm{crit},0} = 0.0134$, and $z_0 = 0.62$. Replacing $W_i(z)$ in Equation~\eqref{eq:cl_limber} with
\begin{equation}
 W_i^{\mathrm{IA}}(z) = F_{\mathrm{IA}}(z)\, n_i^{\Delta}(z)
 \label{eq:nla_ia}
\end{equation}
yields the leading-order IA cross-spectrum $C_\ell^{cI_i}$. Because the CMB--galaxy lensing cross-spectrum alone contains only the GI term and lacks the leverage to constrain higher-order alignment parameters, more flexible models such as tidal alignment and tidal torquing (TATT) \citep{Secco2022} are better suited to joint multi-probe ($n\times2\mathrm{pt}$) analyses that also include galaxy-lensing auto-spectra. In our cross-spectrum-only analysis, higher-order small-scale TATT contributions are further down-weighted by high-$\ell$ CMB lensing noise, so the extra parameters would remain prior-dominated and risk introducing prior-volume projection effects in $S_8$ rather than meaningful physical constraints.  

We therefore retain NLA and examine the sensitivity of our $S_8$ constraint to its parameter choices and to the conservative $\ell < 1000$ scale cut in Section~\ref{sec:robustness}. For $A_{\mathrm{IA}} > 0$, galaxies preferentially align radially toward local overdensities, opposite to the tangential shear of lensed background images, producing a negative $C_\ell^{cI_i}$ that partially cancels $C_\ell^{cG_i}$. Because $W_i^{\mathrm{IA}}(z)$ is localized to $n_i^{\Delta}(z)$ whereas $W_i(z)$ integrates over foreground matter, the two contributions have different redshift and angular-scale dependences; nevertheless, GI suppression can be partially offset by raising $S_8$, inducing a positive degeneracy between $A_{\mathrm{IA}}$ and $S_8$ (Section~\ref{sec:robustness}).

Although the catalogue-level \textsc{METACALIBRATION} response is applied during shear-map construction, residual multiplicative shear biases from blending and shape measurement scale the weak-lensing convergence by $1 + m_i$ while leaving $\kappa_{\mathrm{CMB}}$ unaffected \citep{Heymans2006,Huterer2006,MacCrann2022}. The full model cross-spectrum is therefore
\begin{equation}
 C_\ell^{ci,\mathrm{model}}(\bm{\theta}) = (1+m_i)
 \left[C_\ell^{cG_i}(\bm{\theta}) + C_\ell^{cI_i}(\bm{\theta})\right],
 \label{eq:m_bias}
\end{equation}
where $\bm{\theta}$ comprises the cosmological parameters $(\Omega_{\mathrm{m}}, S_8)$ and ten galaxy-lensing nuisance parameters: $A_{\mathrm{IA}}$, $\eta_{\mathrm{IA}}$, and $\{\Delta z_i, m_i\}_{i=1}^4$, whose priors are summarized in Table~\ref{tab:baseline_params}.

\begin{figure*}[tp]
    \centering
    \includegraphics[width=0.78\textwidth]{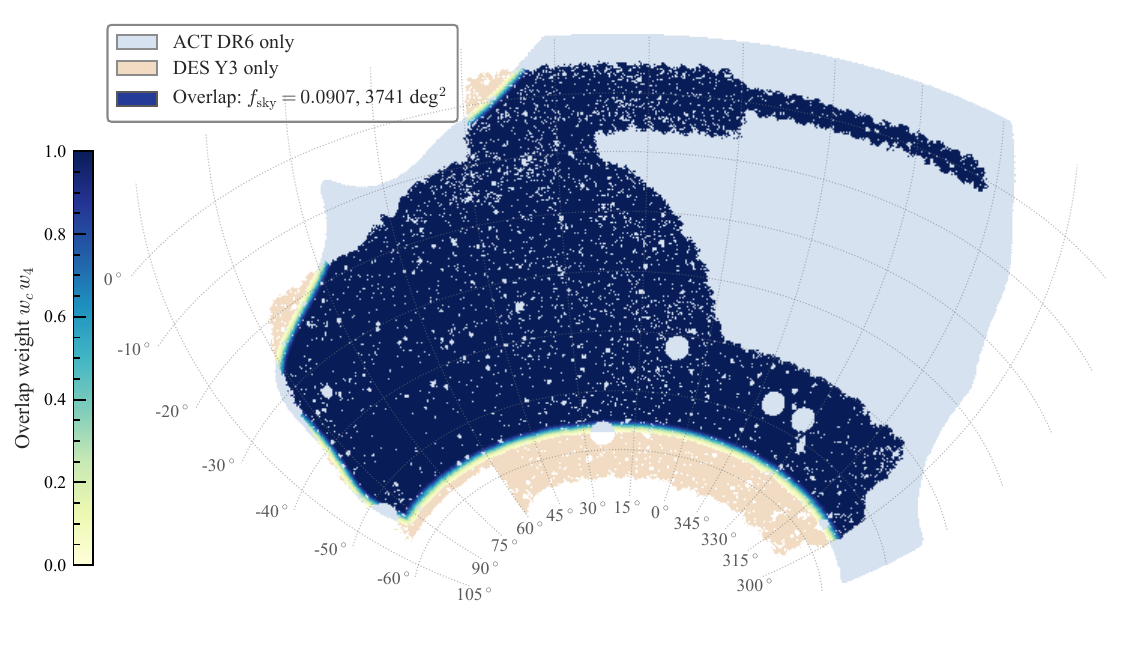}
    \caption{Equatorial survey overlap between ACT DR6 and DES Y3 (illustrated for Bin~4). The color scale shows the overlap weight $w_c(\hat{\mathbf{n}})w_4(\hat{\mathbf{n}})$, yielding a weighted sky fraction $f_{\mathrm{sky},4}^{\mathrm{overlap}} = 0.0907$ ($3741\,\mathrm{deg}^2$, roughly $8\times$ that of ACT DR4 $\times$ DES Y3; \citealt{Shaikh2024}). Nearly the entire DES Y3 wide-field footprint lies within the ACT DR6 lensing region, with smooth $M_c^2$ apodization along the ACT boundary and interior holes tracing bright-source and cluster masks.}
    \label{fig:footprint}
\end{figure*}

\begin{figure*}[tp]
    \centering
    \includegraphics[width=0.995\textwidth]{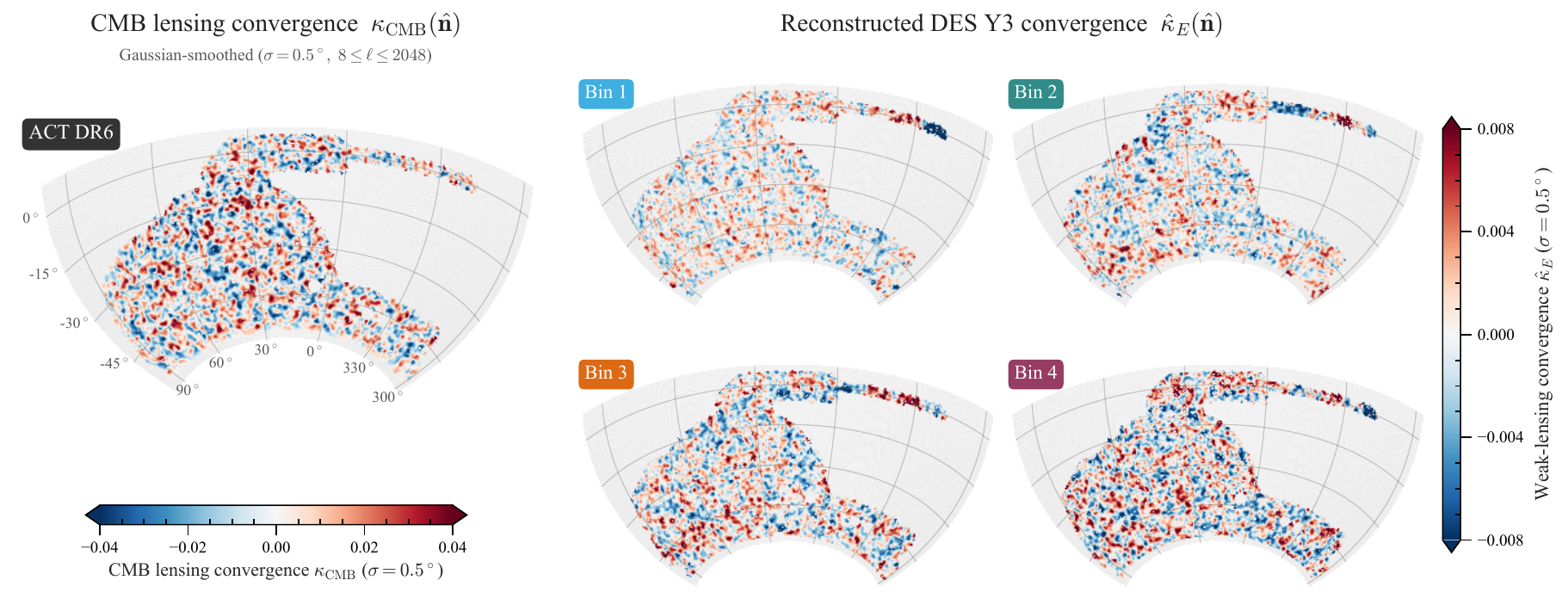}
    \caption{Lensing convergence maps on the ACT DR6 $\times$ DES Y3 survey overlap. \textit{Left column}: ACT DR6 CMB lensing convergence $\kappa_{\mathrm{CMB}}(\hat{\mathbf{n}})$ over $8 \le \ell \le 2048$. \textit{Right two columns}: Curved-sky AKRA~3.0 reconstructed weak-lensing $E$-mode convergence maps $\widehat{\kappa}_E(\hat{\mathbf{n}})$ for DES Y3 tomographic Bins~1--4 on the same overlap footprint. All five maps are smoothed with a common $\sigma = 0.5^\circ$ Gaussian kernel strictly for visualization; no cosmological prior or map smoothing is applied in the actual cross-spectrum and cosmological analysis.}
    \label{fig:kappa_maps}
\end{figure*}

\section{Data and Curved-Sky Convergence Maps}
\label{sec:data}

All convergence maps and survey masks are placed on a common equatorial Hierarchical Equal Area isoLatitude Pixelization (HEALPix; \citealt{Gorski2005}) grid with $N_{\mathrm{side}}=1024$ and RING ordering (pixel area $\Omega_{\mathrm{pix}}\simeq11.80\,\mathrm{arcmin}^2$). We describe the ACT CMB lensing convergence map, the DES tomographic shear samples and pixel noise, the AKRA~3.0 reconstruction, and the windows and filtering used in the cross-spectrum estimator. The corresponding mock construction is described in Section~\ref{sec:covariance}.

\subsection{ACT DR6 CMB Lensing}
\label{sec:act_data}
We use the public ACT DR6 baseline CMB lensing convergence reconstruction derived from combined temperature and polarization data without \textit{Planck} maps \citep{ACTDR6Power,Madhavacheril2024}. The release provides spin-0 convergence harmonic coefficients $\kappa_{\ell m}^{c}$ in equatorial coordinates, an apodized survey mask $M_c$ at $N_{\mathrm{side}}=4096$, and a footprint-averaged reconstruction-noise spectrum $N_\ell^{\kappa\kappa}$, whose applicability to the DES Y3 overlap is tested in our covariance and null diagnostics (Sections~\ref{sec:covariance} and~\ref{sec:across}, and Appendix~\ref{app:covariance}). Before synthesizing the convergence map onto the common $N_{\mathrm{side}}=1024$ grid, we apply the harmonic filter $F_\ell=\mathbb{I}(8\le\ell\le2048)$ to $\kappa_{\ell m}^{c}$ and resample $M_c$ to the same grid. Following \citet{Madhavacheril2024}, we adopt $w_c = M_c^2$ as the effective analysis window, while $F_\ell$ enters the exact bandpower response in Section~\ref{sec:pseudocl}. The resulting ACT DR6 convergence map over the DES Y3 overlap (Figure~\ref{fig:footprint}) is shown in the left column of Figure~\ref{fig:kappa_maps} (smoothed with a $\sigma = 0.5^\circ$ Gaussian kernel for display only).

Extragalactic foregrounds in CMB temperature maps, primarily the thermal Sunyaev--Zel'dovich (tSZ) effect and the cosmic infrared background (CIB), trace the same large-scale matter distribution as galaxy weak lensing and can bias quadratic-estimator cross-spectra through non-Gaussian foreground bispectra \citep{vanEngelen2014,Osborne2014}. Moreover, residual foreground biases in a cross-correlation with low-redshift galaxy lensing can differ from those in the CMB lensing auto-spectrum, since low-redshift tSZ clusters overlap strongly with optical lensing kernels whereas CIB emission peaks at higher redshift. Rather than applying multifrequency tSZ or CIB deprojection (which increases reconstruction noise or requires external \textit{Planck} channels), the ACT DR6 baseline pipeline suppresses extragalactic foregrounds through point-source and cluster subtraction, a profile-hardened temperature quadratic estimator designed to mitigate tSZ leakage, and substantial weight from low-noise polarization channels that are largely insensitive to tSZ and CIB \citep{MacCrann2024}. Accordingly, we do not include an explicit foreground template in our baseline cross-spectrum model, and instead test sensitivity to small angular scales via the conservative $\ell<1000$ scale cut in Section~\ref{sec:scalecut_binning}. We note that this multipole cut probes scale dependence rather than providing a complete foreground separation, leaving direct polarization-only and Compton-$y$ cross-checks to future work (Section~\ref{sec:conclusions}).

\subsection{DES Y3 Source Samples and Shear Maps}
\label{sec:des_data}

We use the DES Y3 \textsc{METACALIBRATION} shape catalogue \citep{Gatti2021}, which comprises $100{,}204{,}026$ selected source galaxies divided into four self-organizing-map photometric-redshift (\textsc{SOMPZ}) tomographic bins \citep{Myles2021}. For each bin, we construct the fiducial source redshift distribution $n_i^{\mathrm{cal}}(z)$ (Figure~\ref{fig:kernels}) within the unmasked tomographic footprint as the shape-weighted distribution of per-galaxy photometric-redshift point estimates, yielding bin mean redshifts $\langle z \rangle = 0.37, 0.55, 0.75$, and $0.94$ \citep{AKRA3}.\footnote{We use the official DES Y3 \textsc{SOMPZ} bin assignments, but build $n_i^{\mathrm{cal}}(z)$ from shape-weighted per-galaxy photo-$z$ point estimates rather than the full \textsc{SOMPZ}+WZ ensemble calibration. This accounts for the slight differences from the mean redshifts in Table~I of \citet{Amon2022}, while the high-redshift bins that dominate our cross-correlation signal (Bins~3 and~4) remain closely aligned.} The Gaussian priors on the mean photometric-redshift shifts $\Delta z_i$ and residual multiplicative shear biases $m_i$ from DES Y3 calibration \citep{Myles2021,MacCrann2022,Secco2022} are summarized in Table~\ref{tab:baseline_params}.

We pixelize the catalogue onto the common $N_{\mathrm{side}} = 1024$ equatorial HEALPix grid following \citet{AKRA3}, to which we refer for bin-level sample statistics, mean \textsc{METACALIBRATION} shear responses, and catalogue-to-map details. For each pixel $p$ with inverse-variance galaxy weights $w_g$, the effective galaxy count $N_{\mathrm{eff},p} = (\sum_{g \in p} w_g)^2 / \sum_{g \in p} w_g^2$ defines the effective source density $n_{\mathrm{eff},p} = N_{\mathrm{eff},p}/\Omega_{\mathrm{pix}}$. In each tomographic bin $i$, the binary footprint mask $M_i$ retains pixels with $n_{\mathrm{eff},p} > 0.5\,\mathrm{arcmin}^{-2}$, preserving more than $98\%$ of the effective weight. Within $M_i = 1$, we form the pixelized shear maps from the weighted mean galaxy ellipticities divided by the bin-averaged \textsc{METACALIBRATION} response (mean response $\bar{R}_i$), with the footprint mean subtracted.

Spatial variations in $N_{\mathrm{eff},p}$ across the footprint induce inhomogeneous pixel-level shape noise. Adopting a uniform per-component ellipticity dispersion $\sigma_e = 0.26$, the shear-noise variance per pixel is
\begin{equation}
 \sigma_{\gamma,p}^2 \simeq \frac{\sigma_e^2}{N_{\mathrm{eff},p}},
 \label{eq:pixel_noise}
\end{equation}
which sets the inverse-variance weights in AKRA~3.0 and the inhomogeneous shape noise in the mocks (Section~\ref{sec:covariance}). In the data, the smaller response $\bar{R}_i$ at higher redshift increases the calibrated shape-noise dispersion across bins \citep{Gatti2021,AKRA3}; the impact of adopting a uniform $\sigma_e = 0.26$ in the mock covariance is assessed against the data-based analytical covariance in Section~\ref{sec:cov_tests} and Appendix~\ref{app:covariance}.

\subsection{Curved-Sky Mass Reconstruction}
\label{sec:akra_maps}

We reconstruct the weak-lensing convergence with curved-sky AKRA~3.0 \citep{AKRA3}. In source bin $i$, the forward model for the observed spin-2 shear harmonics is
\begin{equation}
 \bm\gamma_i^{\mathrm{obs}}=\mathbf A_i\bm\kappa_i+\bm n_i,
 \qquad \mathbf A_i=\mathbf M_i\mathbf D,
 \label{eq:akra_forward}
\end{equation}
where $\bm\kappa_i$ contains the $E$- and $B$-mode convergence coefficients with $2\le\ell\le\ell_{\max}^{\mathrm{field}}$. The operator $\mathbf D$ converts these coefficients to shear harmonics through the inverse of Equation~\eqref{eq:kappa_from_gamma}. The coupling operator $\mathbf M_i$ synthesizes the shear in pixel space, applies the binary footprint mask $M_i$, and transforms the masked field back to harmonic space. The noise $\bm n_i$ has covariance $\mathbf N_i$, with a diagonal pixel-space representation given by Equation~\eqref{eq:pixel_noise}.

Without imposing a cosmological power-spectrum prior, AKRA~3.0 estimates the convergence by solving the regularized normal equations
\begin{equation}
 (\mathbf A_i^{\dagger}\mathbf N_i^{-1}\mathbf A_i
  +\bm\Lambda_i)\widehat{\bm\kappa}_i
 =\mathbf A_i^{\dagger}\mathbf N_i^{-1}
 \bm\gamma_i^{\mathrm{obs}},
 \label{eq:akra}
\end{equation}
where $\dagger$ denotes the adjoint and $\bm\Lambda_i = \lambda_{\mathrm{eff},i}\mathbf I$ is an isotropic regularization term that stabilizes modes poorly constrained by the mask. Following \citet{AKRA3}, we scale the regularization to the pixel-space noise level via $\lambda_{\mathrm{eff},i} \equiv \lambda\,\langle \sigma_{\gamma,p}^{-2}\rangle_{M_i}$, where $\langle \sigma_{\gamma,p}^{-2}\rangle_{M_i}$ is the mean inverse pixel-noise variance over the unmasked footprint $M_i$, so that $\lambda$ is a dimensionless regularization strength relative to the typical noise weight. For the exact solution of Equation~\eqref{eq:akra}, the mean response at fixed input convergence is
\begin{equation}
 \langle\widehat{\bm\kappa}_i\mid\bm\kappa_i\rangle
 =(\mathbf H_i+\bm\Lambda_i)^{-1}\mathbf H_i\bm\kappa_i,
 \qquad \mathbf H_i=\mathbf A_i^{\dagger}\mathbf N_i^{-1}\mathbf A_i,
 \label{eq:akra_response}
\end{equation}
which depends on how strongly each mode is constrained by the observed, noise-weighted shear. While $\bm\Lambda_i$ attenuates modes poorly constrained outside or near the boundaries of the survey mask, a small regularization preserves a near-unit signal response within the observed footprint \citep{AKRA3}, and end-to-end simulations confirm unbiased recovery of the window-convolved cross-spectra (Appendix~\ref{app:reconstruction}).

For the data, we set the reconstruction band limit to $\ell_{\max}^{\mathrm{field}}=2048$ and the dimensionless regularization strength to $\lambda=10^{-3}$ (relative to the mean inverse-noise weight $\langle \sigma_{\gamma,p}^{-2}\rangle_{M_i}$ in each bin). We solve Equation~\eqref{eq:akra} by preconditioned conjugate-gradient (CG) iteration, evaluating matrix-vector products with spin-0 and spin-2 spherical harmonic transforms, to obtain the reconstructed $E$- and $B$-mode convergence maps $\widehat{\kappa}_{E,i}$ and $\widehat{\kappa}_{B,i}$ \citep{AKRA3}. Figure~\ref{fig:kappa_maps} displays the resulting four tomographic weak-lensing convergence maps $\widehat{\kappa}_{E,i}$ alongside the ACT DR6 CMB lensing map on the shared survey overlap, illustrating both tracers in a common scalar representation and the stronger convergence fluctuations toward higher source redshift.

For the 200 mock reconstructions, we use the same forward operator $\mathbf A_i$, footprint masks $M_i$, relative regularization strength $\lambda=10^{-3}$, and band limit $\ell_{\max}^{\mathrm{field}}=2048$ as for the data (Section~\ref{sec:covariance} and Appendix~\ref{app:reconstruction}).

\subsection{Survey Footprints and Analysis Windows}
\label{sec:footprint}

To compute the cross-spectrum in tomographic bin $i$, we combine the ACT DR6 effective window $w_c = M_c^2$ with the unapodized DES Y3 binary analysis window $w_i = M_i$. Leaving $w_i$ unapodized avoids losing sky coverage along the intricate survey boundaries and interior masked holes \citep{Shaikh2024}, while ensuring that the galaxy map enters the estimator with uniform weight only on pixels retained by the source-density cut. The resulting weighted overlap sky fraction is
\begin{equation}
 f_{\mathrm{sky},i}^{\mathrm{overlap}}
 = \frac{1}{4\pi} \int d\Omega\, w_c(\hat{\mathbf{n}})\, w_i(\hat{\mathbf{n}}),
 \label{eq:fsky}
\end{equation}
which weights each retained DES Y3 pixel by the effective ACT DR6 window (Figure~\ref{fig:footprint}). Across Bins~1--4, slight variations in the per-bin source-density masks yield $f_{\mathrm{sky},i}^{\mathrm{overlap}} = 0.0905\text{--}0.0907$ ($3735\text{--}3741\,\mathrm{deg}^2$), increasing the overlap area by about a factor of eight compared with the $\approx 450\,\mathrm{deg}^2$ footprint of ACT DR4 $\times$ DES Y3 \citep{Shaikh2024}.

In the \textsc{NaMaster} pseudo-$C_\ell$ estimator \citep{Alonso2019}, we treat the released ACT DR6 map as already window-weighted and use $w_c=M_c^2$ as its window in the mode-coupling calculation. We explicitly multiply the full-sky mock $\kappa_{\mathrm{CMB}}$ realizations (Section~\ref{sec:covariance}) by $w_c$, implementing the same assumed effective window in the simulations. For each reconstructed weak-lensing convergence map, \textsc{NaMaster} applies the binary window $w_i$ and deconvolves the $N_{\mathrm{side}}=1024$ HEALPix pixel window function. Together with the ACT harmonic filter $F_\ell$, these operators determine the bandpower response for the adopted window model (Section~\ref{sec:pseudocl}).
We validate the combined AKRA~3.0 reconstruction, survey windowing, and pixel-window treatment with end-to-end mock cross-spectrum measurements in Appendix~\ref{app:reconstruction}.

\section{Estimators and Measurement Pipeline}
\label{sec:method}

We project the model cross-spectra through the bandpower estimator and fit the four tomographic measurements jointly with their full covariance (Figure~\ref{fig:pipeline}).

\subsection{Cross-Spectrum Estimation and Data Vector}
\label{sec:pseudocl}
\label{sec:datavector}

We measure the tomographic cross-power spectra with the scalar pseudo-$C_\ell$ estimator in \textsc{NaMaster} \citep{Alonso2019}. From the window-weighted ACT DR6 map and each masked AKRA~3.0 galaxy convergence map $w_i\widehat\kappa_{E,i}$, \textsc{NaMaster} computes the coupled pseudo-cross-spectrum, accounts for the survey windows $(w_c,w_i)$ and the $N_{\mathrm{side}}=1024$ HEALPix pixel window of the weak-lensing map via its mode-coupling matrix, and decouples the result into bandpowers $\widehat C_b^{ci}$ indexed by $b$. Stacking $\widehat C_b^{ci}$ across the four source bins forms the data vector $\bm d$ of length $p$. Independent CMB lensing reconstruction noise and galaxy shape noise contribute to the covariance without biasing the mean cross-spectrum \citep{Tristram2005,Alonso2019}. Forward-modeling the unbinned theory spectra through the same estimator and ACT harmonic filter $F_\ell$ (Section~\ref{sec:footprint}) gives the model vector $\bm t(\bm\theta)$ with elements
\begin{equation}
 t_{ib}(\bm\theta)=\sum_{\ell=2}^{\ell_{\max}^{\mathrm{field}}}
 \mathcal R_{b\ell}^{ci} C_\ell^{ci,\mathrm{model}}(\bm\theta),
 \qquad \mathcal R_{b\ell}^{ci}=\mathcal W_{b\ell}^{ci}F_\ell,
 \label{eq:band_response}
\end{equation}
where $\mathcal R_{b\ell}^{ci}$ is the total bandpower response and $\mathcal W_{b\ell}^{ci}$ is the \textsc{NaMaster} bandpower window matrix encoding the mode-coupling inversion, multipole binning, and weak-lensing pixel-window deconvolution.

We evaluate the spherical harmonic transforms with three refinement iterations up to $\ell_{\max}^{\mathrm{field}} = 2048$ and adopt four multipole-binning schemes (rounding all band edges to integers):
\begin{enumerate}
    \item \emph{Linear, $30 \le \ell < 1830$ (baseline):} nine bands of width $\Delta\ell = 200$ per source bin ($p = 36$).
    \item \emph{Logarithmic, $30 \le \ell < 1830$:} nine logarithmically spaced bands per source bin over the same range ($p = 36$).
    \item \emph{Linear, $30 \le \ell < 1000$:} six linearly spaced bands per source bin ($p = 24$).
    \item \emph{Logarithmic, $30 \le \ell < 1000$:} six logarithmically spaced bands per source bin ($p = 24$).
\end{enumerate}
The first scheme defines our baseline data vector, while the remaining three serve as robustness tests. The $\ell \ge 30$ cut excludes large angular scales susceptible to finite-footprint, mean-field, and non-Limber effects (Section~\ref{sec:cl_theory}), while $\ell < 1000$ tests sensitivity to small-scale modeling. All four schemes use uniform multipole weights, a low-$\ell$ guard band $[2,30)$, and width-$50$ high-$\ell$ guard bands (truncated at $\ell_{\max}^{\mathrm{field}}$) for the mode-coupling inversion only. Each scheme has its own workspaces, bandpower responses, and covariance matrices.

Cross-correlating $\kappa_{\mathrm{CMB}}$ with the galaxy $B$ mode yields a parity-odd spectrum with zero expectation for parity-invariant lensing. The stacked $B$-mode bandpowers $\bm d_0$ test for contamination correlated with $\kappa_{\mathrm{CMB}}$, including residual $E$-to-$B$ leakage.

\subsection{Covariance Estimation}
\label{sec:covariance}

The shared $\kappa_{\mathrm{CMB}}$ map and overlapping galaxy lensing kernels correlate the four tomographic cross-spectra. In the full-sky Gaussian limit, their covariance is
\begin{equation}
\begin{split}
 &\operatorname{Cov}_{\mathrm G}(\widehat C_\ell^{ci},
 \widehat C_{\ell'}^{cj})=\frac{\delta_{\ell\ell'}}{2\ell+1}\\
 &\quad\times\left[(C_\ell^{cc}+N_\ell^{cc})
 (C_\ell^{ij}+N_\ell^{ij})+C_\ell^{ci}C_\ell^{cj}\right],
\end{split}
\label{eq:gcov}
\end{equation}
where $N_\ell^{ab}$ denotes the noise spectrum between fields $a$ and $b$, and we assume vanishing CMB--galaxy lensing cross-noise. Equation~\eqref{eq:gcov} serves as an idealized full-sky Gaussian reference that explains the physical origin of inter-bin correlations. Because survey windows couple distinct multipoles and realistic weak-lensing maps contain non-Gaussian fluctuations and inhomogeneous noise, we estimate the joint covariance directly in bandpower space using both end-to-end simulations ($\widehat{\bm\Sigma}_{\mathrm{Sim}}$) and a mask-coupled analytical Gaussian generalization ($\bm\Sigma_{\mathrm{Gauss}}$).

For our baseline sample covariance $\widehat{\bm\Sigma}_{\mathrm{Sim}}$, we generate $N_s=200$ correlated full-sky realizations of $\kappa_{\mathrm{CMB}}$ and the four tomographic weak-lensing convergence fields at $N_{\mathrm{side}}=1024$ using the inverse-Gaussianization method \citep{2016PhRvD..94h3520Y,2020ApJ...897...14C}. 
In this method, a local monotonic mapping transforms each non-Gaussian weak-lensing convergence field into a Gaussian variable \citep{2011PhRvD..84b3523Y,2012PhRvD..86b3515Y}, allowing correlated realizations to be drawn rapidly from the Gaussianized angular power spectra and mapped back to non-Gaussian convergence. We calibrate these mappings for each source bin with the fiducial simulation in the \textit{Kun} suite \citep{Chen2025CSSTEmu}, and combine them with the input angular power spectra (computed with the \textsc{CSST} Emulator described in Section~\ref{sec:likelihood}) to obtain the Gaussianized auto- and cross-power spectra following \citet{2016PhRvD..94h3520Y} and \citet{2025PhRvD.111j3507Z}.
 We then draw the correlated Gaussian random fields with \textsc{GLASS} \citep{Tessore2023},\footnote{Implemented via \texttt{glass.fields.\_generate\_grf}.} retaining all cross-correlations among the tomographic galaxy bins and $\kappa_{\mathrm{CMB}}$. Applying the inverse mappings yields the non-Gaussian weak-lensing convergence realizations.

Each mock realization is processed through the same observational and estimator steps as the data. We convert each weak-lensing convergence field to spin-2 shear, add inhomogeneous Gaussian shape noise with $\sigma_e=0.26$ and pixel variance given by Equation~\eqref{eq:pixel_noise}, and reconstruct the masked maps with AKRA~3.0. For each $\kappa_{\mathrm{CMB}}$ realization, we add independent Gaussian noise drawn from the released $N_\ell^{\kappa\kappa}$ and apply the filter $F_\ell$ and effective window $w_c$ (Section~\ref{sec:footprint}). Measuring the mock bandpowers with the data workspaces yields the unbiased sample covariance $\widehat{\bm\Sigma}_{\mathrm{Sim}}$ (normalized by $N_s-1$). Under the Gaussian sampling approximation, the baseline precision matrix includes the Hartlap correction \citep{Hartlap2007},
\begin{equation}
 \bm\Psi=\alpha\widehat{\bm\Sigma}_{\mathrm{Sim}}^{-1},
 \qquad \alpha=\frac{N_s-p-2}{N_s-1}.
 \label{eq:hartlap}
\end{equation}

As an independent cross-check, we compute an analytical Gaussian covariance $\bm\Sigma_{\mathrm{Gauss}}$ for the masked bandpowers with \textsc{NaMaster} \citep{Alonso2019}. To generalize Equation~\eqref{eq:gcov} to the masked estimator, we use the improved narrow-kernel approximation (iNKA) of \citet{Nicola2021}, which refines the Gaussian pseudo-spectrum covariance approximation of \citet{GarciaGarcia2019}. For the field pairs $(a,b)$ entering the ten distinct tomographic covariance blocks, we supply the measured total auto- and cross-pseudo-spectra divided by $\langle w_a w_b\rangle_{\mathrm{sky}}$. Because $\bm\Sigma_{\mathrm{Gauss}}$ is analytical, its inverse $\bm\Psi=\bm\Sigma_{\mathrm{Gauss}}^{-1}$ is used directly without the Hartlap correction. In contrast, the simulation covariance $\widehat{\bm\Sigma}_{\mathrm{Sim}}$ also captures non-Gaussian map fluctuations, inhomogeneous galaxy shape noise, AKRA~3.0 reconstruction noise propagation, and exact mask coupling. We compare $\bm\Sigma_{\mathrm{Gauss}}$ with $\widehat{\bm\Sigma}_{\mathrm{Sim}}$ in Appendix~\ref{app:covariance}. Applying the same iNKA construction to the galaxy $B$-mode maps yields the dedicated covariance $\bm\Sigma_0$ used for $\chi^2_{\mathrm{null},B}=\bm d_0^{\mathsf T}\bm\Sigma_0^{-1}\bm d_0$, the template projection amplitude $A_B^{\mathrm{AKRA}}$, and the Cholesky-whitened residual normality test in Section~\ref{sec:across}.

\subsection{Likelihood and Fixed-Cosmology Amplitude Inference}
\label{sec:likelihood_across}

Both our fixed-cosmology amplitude tests and our full cosmological fits (Section~\ref{sec:likelihood}) evaluate a Gaussian likelihood with a fixed precision matrix $\bm\Psi$,
\begin{equation}
 -2\ln\mathcal L(\bm\theta)=
 [\bm d-\bm t(\bm\theta)]^{\mathsf T}\bm\Psi
 [\bm d-\bm t(\bm\theta)]+\mathrm{const.},
 \label{eq:likelihood}
\end{equation}
where $\bm\Psi$ is the Hartlap-corrected simulation precision matrix of Equation~\eqref{eq:hartlap} in the baseline analysis (or $\bm\Sigma_{\mathrm{Gauss}}^{-1}$ in the analytical-covariance cross-check).

Before varying $(\Omega_{\mathrm m},S_8)$, we test the overall cross-spectrum normalization and its degeneracy with intrinsic alignments at a fixed fiducial reference point: the \textit{Planck} 2018 cosmology ($\Omega_{\mathrm m}=0.3153$, $\sigma_8=0.8111$, and the remaining fixed parameters listed in Section~\ref{sec:likelihood}) 
together with our baseline nuisance-prior means ($m_i=\bar m_i$ and $\Delta z_i=0$ from DES Y3 calibration, and $\eta_{\mathrm{IA}}=1.66$ following \citet{Shaikh2024}; Table~\ref{tab:baseline_params}).
We evaluate the unbinned gravitational and unit-$A_{\mathrm{IA}}$ cross-spectra directly from exact integer-$\ell$ \textsc{CCL} calculations without sparse multipole interpolation, project them through Equation~\eqref{eq:band_response}, and absorb the prior-mean shear-calibration factors $1+\bar m_i$. Stacking all four source bins defines the fixed calibrated bandpower templates $\bm t_G$ and $\bm t_I$, with elements
\begin{equation}
\begin{split}
 t_{G,ib} &= (1+\bar m_i)\sum_{\ell=2}^{\ell_{\max}^{\mathrm{field}}}
 \mathcal R_{b\ell}^{ci}\,C_\ell^{cG_i,\mathrm{fid}},\\
 t_{I,ib} &= (1+\bar m_i)\sum_{\ell=2}^{\ell_{\max}^{\mathrm{field}}}
 \mathcal R_{b\ell}^{ci}\,C_\ell^{cI_i,\mathrm{fid}}\big|_{A_{\mathrm{IA}}=1}.
\end{split}
\label{eq:fixed_templates}
\end{equation}
Scaling the gravitational template by $A_{\mathrm{cross}}$ specializes the model vector in Equation~\eqref{eq:likelihood} to the linear two-parameter form
\begin{equation}
 \bm t(A_{\mathrm{cross}},A_{\mathrm{IA}}) = A_{\mathrm{cross}}\,\bm t_G + A_{\mathrm{IA}}\,\bm t_I,
 \label{eq:across_aia_model}
\end{equation}
with design matrix $\mathbf X=(\bm t_G,\bm t_I)$, data Fisher (precision) matrix $\mathbf F_{\mathrm{like}}=\mathbf X^{\mathsf T}\bm\Psi\mathbf X$, and normal-equation vector $\bm b_{\mathrm{like}}=\mathbf X^{\mathsf T}\bm\Psi\bm d$. We consider two analytic IA prescriptions, evaluated under both $\widehat{\bm\Sigma}_{\mathrm{Sim}}$ and $\bm\Sigma_{\mathrm{Gauss}}$:
\begin{enumerate}
    \item \emph{Fixed IA ($A_{\mathrm{IA}}=A_{\mathrm{IA}}^{\mathrm{fixed}}$).} Conditioning on a fixed $A_{\mathrm{IA}}$ yields the one-parameter gravitational amplitude ($\mathrm{dof}=p-1$),
    \begin{equation}
     \widehat A_{\mathrm{cross}}\big|_{A_{\mathrm{IA}}} =
     \frac{\bm t_G^{\mathsf T}\bm\Psi(\bm d-A_{\mathrm{IA}}\bm t_I)}
     {\bm t_G^{\mathsf T}\bm\Psi\bm t_G},
     \label{eq:afit}
    \end{equation}
    with conditional uncertainty $\sigma_A \equiv \sigma(A_{\mathrm{cross}}\big|_{A_{\mathrm{IA}}}) = (\bm t_G^{\mathsf T}\bm\Psi\bm t_G)^{-1/2}$, which we evaluate at the fiducial IA prior mean $A_{\mathrm{IA}}=0.35$ \citep{Shaikh2024} (and at $A_{\mathrm{IA}}=0$ as a no-IA control). Because parity-odd $B$ modes have zero expected IA contribution under NLA, the companion $B$-mode projection onto $\bm t_G$ applies zero IA subtraction, $A_B^{\mathrm{AKRA}}=(\bm t_G^{\mathsf T}\bm\Sigma_0^{-1}\bm d_0)/(\bm t_G^{\mathsf T}\bm\Sigma_0^{-1}\bm t_G)$, with uncertainty $(\bm t_G^{\mathsf T}\bm\Sigma_0^{-1}\bm t_G)^{-1/2}$.
    \item \emph{Gaussian IA prior ($A_{\mathrm{IA}}\sim\mathcal{N}(\mu_{\mathrm{IA}},\sigma_{\mathrm{IA}}^2)$).} Adding the prior precision matrix $\mathbf P_0=\mathrm{diag}(0,\sigma_{\mathrm{IA}}^{-2})$ (with prior mean $\mu_{\mathrm{IA}}$ and standard deviation $\sigma_{\mathrm{IA}}$) to the normal equations yields the exact Gaussian joint posterior for $\bm a=(A_{\mathrm{cross}},A_{\mathrm{IA}})^{\mathsf T}$, with posterior precision matrix $\mathbf F_{\mathrm{post}}=\mathbf F_{\mathrm{like}}+\mathbf P_0$, posterior covariance $\operatorname{Cov}(A_{\mathrm{cross}},A_{\mathrm{IA}})=\mathbf F_{\mathrm{post}}^{-1}$, and posterior mean (maximum a posteriori) estimate $\widehat{\bm a}=(\widehat A_{\mathrm{cross}},\widehat A_{\mathrm{IA}})^{\mathsf T}$ given by
    \begin{equation}
     \widehat{\bm a} = \mathbf F_{\mathrm{post}}^{-1}\!\left[\bm b_{\mathrm{like}}+\mathbf P_0(0,\mu_{\mathrm{IA}})^{\mathsf T}\right],
     \label{eq:across_aia_post}
    \end{equation}
    evaluated with the fiducial Gaussian IA prior $(\mu_{\mathrm{IA}},\sigma_{\mathrm{IA}})=(0.35,0.65)$ from \citet{Shaikh2024}.
\end{enumerate}
Against the zero-signal null $(A_{\mathrm{cross}},A_{\mathrm{IA}})=(0,0)$ with $\chi^2_{\mathrm{null}}=\bm d^{\mathsf T}\bm\Psi\bm d$, the fixed-IA detection significance is $\sqrt{\max(\chi^2_{\mathrm{null}}-\chi^2_{\min},0)}$ ($\mathrm{dof}=1$), where $\chi^2_{\min}=[\bm d-\bm t(\widehat A_{\mathrm{cross}}\big|_{A_{\mathrm{IA}}},A_{\mathrm{IA}})]^{\mathsf T}\bm\Psi[\bm d-\bm t(\widehat A_{\mathrm{cross}}\big|_{A_{\mathrm{IA}}},A_{\mathrm{IA}})]$ is the minimum data chi-square of the fixed-$A_{\mathrm{IA}}$ fit. For the two-parameter model, the detection significance converts the upper-tail probability of $\Delta\chi^2_{\mathrm{null}}=\chi^2_{\mathrm{null}}-\chi^2_{\mathrm{flat}}$ under a $\chi_2^2$ distribution ($\mathrm{dof}=2$) into a two-sided Gaussian significance, where $\chi^2_{\mathrm{flat}}=[\bm d-\mathbf X\widehat{\bm a}_{\mathrm{flat}}]^{\mathsf T}\bm\Psi[\bm d-\mathbf X\widehat{\bm a}_{\mathrm{flat}}]$ is the unconstrained two-parameter likelihood minimum at $\widehat{\bm a}_{\mathrm{flat}}=\mathbf F_{\mathrm{like}}^{-1}\bm b_{\mathrm{like}}$. Independently of any signal template, we also convert the upper-tail probability of $\chi^2_{\mathrm{null}}$ under a $\chi_p^2$ distribution (with $p$ bandpowers) into a one-sided Gaussian significance.

\subsection{Emulator-Accelerated Cosmological Inference}
\label{sec:likelihood}

In flat $\Lambda\mathrm{CDM}$, we infer $(\Omega_{\mathrm m},S_8)$ while jointly marginalizing over all ten galaxy-lensing nuisance parameters of Section~\ref{sec:systematics_theory} using the Gaussian likelihood of Equation~\eqref{eq:likelihood}. Because $m_i$ is varied freely here rather than fixed at $\bar m_i$ inside the reference templates of Equation~\eqref{eq:fixed_templates}, we combine Equations~\eqref{eq:m_bias} and~\eqref{eq:band_response} to isolate the exact algebraic dependence on both $1+m_i$ and $A_{\mathrm{IA}}$:
\begin{equation}
\begin{split}
 t_{ib}(\bm\theta)=(1+m_i)\big[&G_{ib}(\Omega_{\mathrm m},S_8,\Delta z_i)\\
 &+A_{\mathrm{IA}}\,I_{ib}(\Omega_{\mathrm m},S_8,\Delta z_i,
 \eta_{\mathrm{IA}})\big],
\end{split}
\label{eq:emulator_basis}
\end{equation}
where $G_{ib}=\sum_{\ell=2}^{\ell_{\max}^{\mathrm{field}}} \mathcal R_{b\ell}^{ci}\,C_\ell^{cG_i}$ and $I_{ib}=\sum_{\ell=2}^{\ell_{\max}^{\mathrm{field}}} \mathcal R_{b\ell}^{ci}\,C_\ell^{cI_i}\big|_{A_{\mathrm{IA}}=1}$ are the uncalibrated, window-projected gravitational and unit-$A_{\mathrm{IA}}$ bandpower basis templates. Only these basis templates depend nonlinearly on the parameters (three for $G_{ib}$ and four for $I_{ib}$ per source bin), allowing us to tabulate them on a parameter grid and interpolate with cubic splines for each multipole scheme, enabling rapid evaluation of the full 12-parameter model during posterior sampling with negligible interpolation error ($\lesssim0.01\sigma$ in $\sqrt{\Delta\chi^2}$ for the baseline model).

In all cosmological fits, we set $\sigma_8=S_8\sqrt{0.3/\Omega_{\mathrm m}}$ and fix the remaining cosmological parameters to the \textit{Planck} 2018 baseline values \citep{Planck2020}: $\Omega_{\mathrm b}=0.0493$, $h=0.6736$, $n_{\mathrm s}=0.9649$, and $\sum m_\nu=0.06\,\mathrm{eV}$, with $\Omega_{\mathrm c}=\Omega_{\mathrm m}-\Omega_{\mathrm b}-\Omega_\nu$. Our baseline nonlinear matter power spectrum uses \textsc{CAMB} \citep{Lewis2000} with revised \textsc{Halofit} \citep{Takahashi2012} through \textsc{CCL}. As an alternative prescription to test modeling sensitivity, we also evaluate the nonlinear matter power spectrum using the \textsc{CSST} Cosmological Emulator \citep{Chen2025CSSTEmu}, matched smoothly to \textsc{CAMB}+\textsc{Halofit} outside the emulator parameter domain.

We sample the posterior with the ensemble Markov chain Monte Carlo sampler \textsc{emcee} \citep{ForemanMackey2013}, adopting the priors in Table~\ref{tab:baseline_params}. All chains use 72 walkers initialized near the maximum a posteriori (MAP) point and are run to convergence (exceeding $50$ integrated autocorrelation times after burn-in).

\begin{table}[!htbp]
    \centering
    \renewcommand{\arraystretch}{1.15}
    \caption{Baseline priors and marginalized posterior constraints ($68\%$ credible intervals). We derive $\sigma_8=S_8\sqrt{0.3/\Omega_{\mathrm m}}$ from the sampled cosmology. Here $\mathcal{U}(a,b)$ denotes a uniform prior on $[a,b]$ and $\mathcal{N}(\mu,\sigma^2)$ denotes a Gaussian prior with mean $\mu$ and variance $\sigma^2$. The Gaussian priors on $\Delta z_i$ and $m_i$ follow the DES Y3 calibrations \citep{Myles2021,Cordero2022,MacCrann2022,Amon2022,Secco2022,Shaikh2024}, whereas the fiducial Gaussian priors on $(A_{\mathrm{IA}},\eta_{\mathrm{IA}})$ follow \citet{Shaikh2024}. Emulator bounds truncate the priors on $\eta_{\mathrm{IA}}$ and $\Delta z_i$ at $\mu\pm4\sigma$, and the $\Delta z_i$ and $m_i$ posteriors remain prior-dominated.}
    \label{tab:baseline_params}
    \begin{tabular}{lcc}
        \hline
        Parameter & Prior & Posterior (68\% CI) \\
        \hline
        \multicolumn{3}{l}{\textit{Cosmological parameters}} \\
        $\Omega_{\mathrm{m}}$
            & $\mathcal{U}(0.11, 0.89)$
            & $0.288^{+0.093}_{-0.074}$ \\
        $\sigma_8$
            & Derived
            & $0.844^{+0.122}_{-0.108}$ \\
        $S_8$
            & $\mathcal{U}(0.52, 1.02)$
            & $0.825 \pm 0.039$ \\
        \hline
        \multicolumn{3}{l}{\textit{Intrinsic alignment parameters}} \\
        $A_{\mathrm{IA}}$
            & $\mathcal{N}(0.35, 0.65^2)$
            & $0.52^{+0.54}_{-0.59}$ \\
        $\eta_{\mathrm{IA}}$
            & $\mathcal{N}(1.66, 4.0^2)$
            & $0.78^{+3.35}_{-2.82}$ \\
        \hline
        \multicolumn{3}{l}{\textit{Photometric redshift shifts}} \\
        $\Delta z_1$
            & $\mathcal{N}(0.0, 0.018^2)$
            & $+0.003 \pm 0.017$ \\
        $\Delta z_2$
            & $\mathcal{N}(0.0, 0.015^2)$
            & $-0.002 \pm 0.014$ \\
        $\Delta z_3$
            & $\mathcal{N}(0.0, 0.011^2)$
            & $+0.004 \pm 0.011$ \\
        $\Delta z_4$
            & $\mathcal{N}(0.0, 0.017^2)$
            & $-0.007 \pm 0.016$ \\
        \hline
        \multicolumn{3}{l}{\textit{Multiplicative shear biases}} \\
        $m_1$
            & $\mathcal{N}(-0.006, 0.009^2)$
            & $-0.006 \pm 0.009$ \\
        $m_2$
            & $\mathcal{N}(-0.020, 0.008^2)$
            & $-0.020 \pm 0.008$ \\
        $m_3$
            & $\mathcal{N}(-0.024, 0.008^2)$
            & $-0.025 \pm 0.008$ \\
        $m_4$
            & $\mathcal{N}(-0.037, 0.008^2)$
            & $-0.036 \pm 0.008$ \\
        \hline
    \end{tabular}
\end{table}

\section{Cosmological Results}
\label{sec:results}

Applying the pipeline of Section~\ref{sec:method} to the ACT DR6 and DES Y3 convergence maps, we present the measured cross-spectra, null tests, cosmological constraints, and consistency checks below.

\begin{figure*}[tp]
    \centering
    \includegraphics[width=0.98\textwidth]{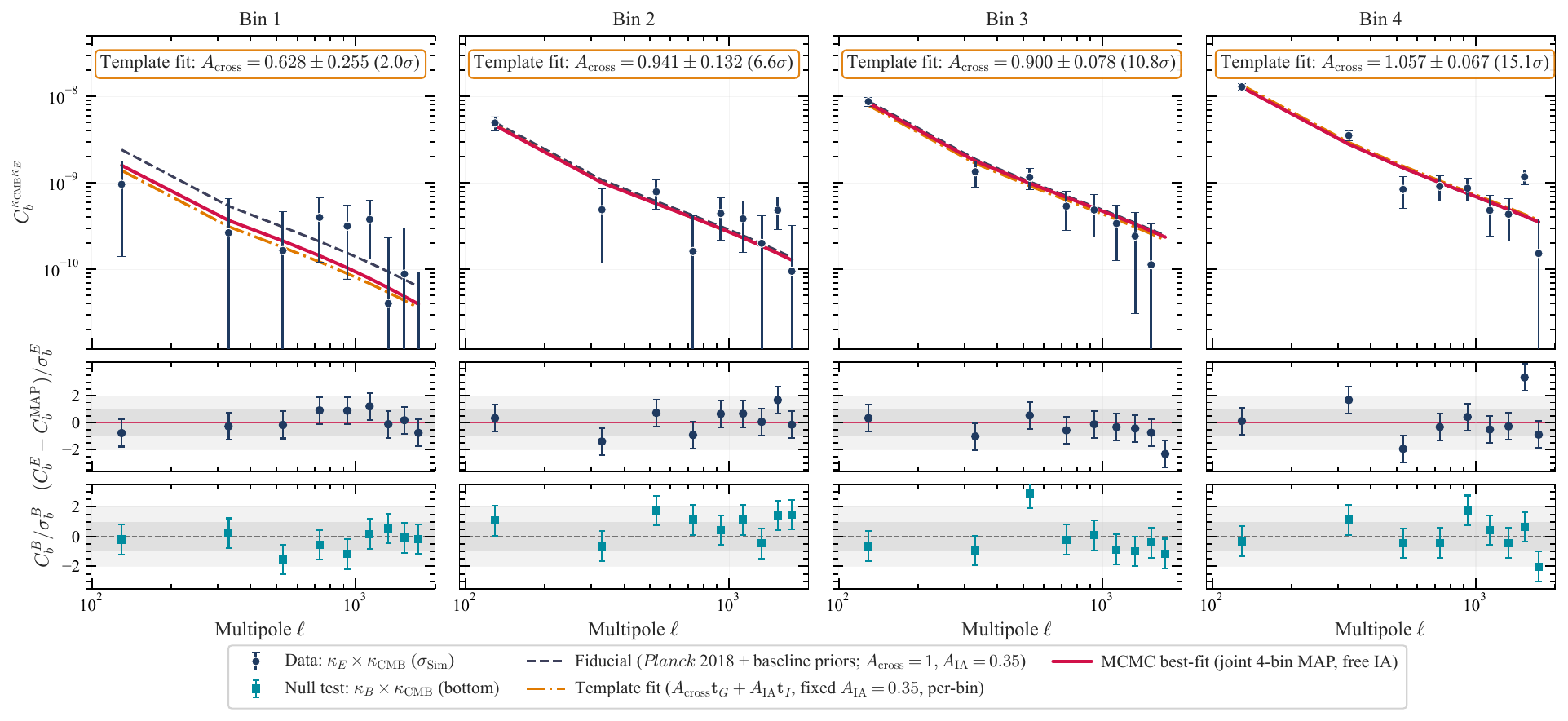}
    \caption{Tomographic convergence cross-power spectra. \textit{Top panels}: Measured $E$-mode bandpowers $C_b^{\kappa_{\mathrm{CMB}}\kappa_E}$ (points with simulation covariance error bars) compared with the window-convolved fiducial model (\textit{Planck} 2018 evaluated at the baseline nuisance-prior means, $A_{\mathrm{cross}}=1$, $A_{\mathrm{IA}}=0.35$; dashed), per-bin fixed-IA template fits $A_{\mathrm{cross}}\bm t_G + A_{\mathrm{IA}}\bm t_I$ at $A_{\mathrm{IA}}=0.35$ from Equation~\eqref{eq:afit} (dash-dotted, with best-fit amplitudes boxed in each panel; Table~\ref{tab:across_null}), and the joint four-bin MCMC MAP fit with free IA (solid). \textit{Middle panels}: Normalized $E$-mode residuals relative to the joint MCMC MAP bandpowers, $(C_b^E - C_b^{\mathrm{MAP}})/\sigma_b^E$. \textit{Bottom panels}: Normalized parity-odd $B$-mode cross-spectra $C_b^B/\sigma_b^B$, consistent with zero across all four bins.}
    \label{fig:cl_data}
\end{figure*}

\subsection{Cross-Power Spectra}
\label{sec:cl_results}

Figure~\ref{fig:cl_data} shows the measured tomographic $E$- and $B$-mode convergence cross-power spectra across the four DES Y3 source bins. From Bin~1 to Bin~4, the $E$-mode cross-signal increases by roughly a factor of five because more distant source galaxies have higher lensing efficiency at a given foreground distance and overlap with the CMB lensing kernel over a longer line of sight (Figure~\ref{fig:kernels}). Although each linear band contains more harmonic modes at higher multipoles, the rise in ACT DR6 reconstruction noise $N_\ell^{\kappa\kappa}$ above $\ell\sim800$ offsets this gain. The product of $N_\ell^{\kappa\kappa}$ with the independent galaxy shape noise dominates the bandpower variance, causing the uncertainties on $C_b$ to level off while the cross-spectrum signal continues to fall, so the high-$\ell$ bands carry limited statistical weight.

In the reference \textit{Planck} 2018 prediction, the negative GI alignment contribution partially cancels the gravitational signal, and the negative multiplicative shear biases $m_i$ further reduce the amplitude through the factors $1+m_i$. Together, these nuisance corrections lower the covariance-weighted reference normalization by about $8\%$ relative to a purely gravitational \textit{Planck} 2018 spectrum. The baseline MAP spectrum exhibits a comparable reduction. Testing all 36 measured $E$-mode bandpowers against zero signal without assuming a spectral template yields $\chi^2_{\mathrm{null}}=334.81$ for $36$ degrees of freedom, corresponding to a $14.8\sigma$ detection under the fixed-covariance Gaussian approximation.

\subsection{\texorpdfstring{$B$}{B}-Mode Null Tests and Lensing Amplitude \texorpdfstring{$A_{\mathrm{cross}}$}{Across}}
\label{sec:across}

\begin{figure}[!htbp]
    \centering
    \includegraphics[width=0.96\columnwidth]{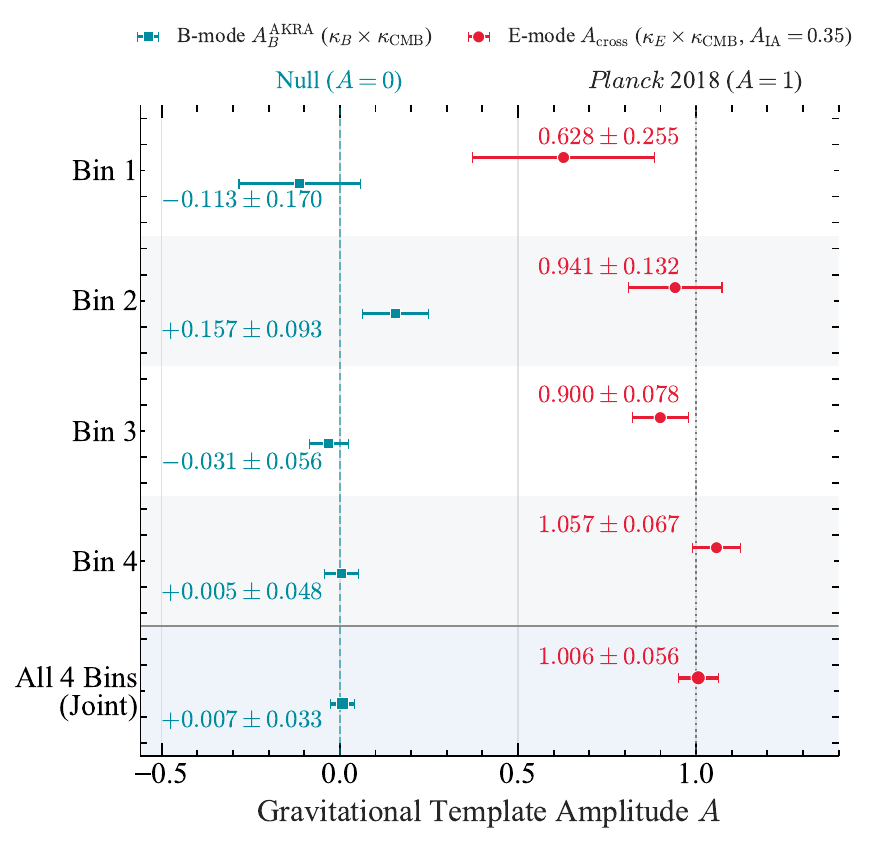}
    \caption{Gravitational template amplitudes of the $E$- and $B$-mode cross-spectra from Equation~\eqref{eq:afit} at fixed $A_{\mathrm{IA}}=0.35$ (with zero IA subtraction for the parity-odd $B$ modes). Projecting the $B$-mode bandpowers onto $\bm t_G$ tests for coherent $E$-to-$B$ leakage. Independent galaxy shape noise renders the $B$-mode projections nearly uncorrelated across source bins, whereas shared foreground lenses and the common $\kappa_{\mathrm{CMB}}$ map correlate the $E$-mode amplitudes.}
    \label{fig:across_bmode}
\end{figure}

Table~\ref{tab:across_null} and Figure~\ref{fig:across_bmode} summarize the $B$-mode null tests and the fixed-$A_{\mathrm{IA}}=0.35$ gravitational amplitude fits of Equation~\eqref{eq:afit}. The galaxy $B$-mode cross-spectra are consistent with zero in every source bin and in the joint measurement, yielding $\chi^2_{\mathrm{null},B}/\mathrm{dof}=39.11/36$ ($\mathrm{PTE}=0.332$; Table~\ref{tab:across_null}). As a broader test of the Gaussian null model, we apply the Cholesky factorization $\bm\Sigma_0=\mathbf L_0\mathbf L_0^{\mathsf T}$ and find that the whitened residuals $\mathbf L_0^{-1}\bm d_0$ are consistent with a standard normal distribution (Kolmogorov--Smirnov $p=0.741$). Projecting the $B$-mode bandpowers onto the calibrated gravitational $E$-mode template $\bm t_G$ gives $A_B^{\mathrm{AKRA}}=+0.007\pm0.033$ (Figure~\ref{fig:across_bmode}), constraining coherent $E$-to-$B$ leakage to $+0.7\%\pm3.3\%$ ($1\sigma$) of the fiducial gravitational signal.

For the $E$-mode cross-spectra, jointly fitting all 36 bandpowers over $30\le\ell<1830$ at fixed $A_{\mathrm{IA}}=0.35$ and DES Y3 prior-mean calibration with the baseline simulation covariance yields $A_{\mathrm{cross}}=1.006\pm0.056$ ($\chi^2_{\min}/\mathrm{dof}=41.29/35$, probability to exceed $\mathrm{PTE}=0.215$), in agreement with the \textit{Planck} 2018 gravitational normalization within $0.11\sigma$. Concentrating the signal along this single amplitude direction increases the null-rejection significance from the template-independent $14.8\sigma$ to $17.1\sigma$ ($\sqrt{\Delta\chi^2_{\mathrm{null}}}=17.13\sigma$). The analytical Gaussian covariance yields a consistent joint amplitude, $A_{\mathrm{cross}}=0.969\pm0.058$ ($15.9\sigma$, $\chi^2_{\min}/\mathrm{dof}=38.93/35$, $\mathrm{PTE}=0.297$). The slightly lower significance arises because the data-based Gaussian covariance captures the larger shape noise in Bin~4 and gives less weight to that bin (Section~\ref{sec:cov_tests} and Appendix~\ref{app:covariance}). In the single-bin fits, the lower PTE in Bin~4 is driven primarily by a localized upward fluctuation in the band $1430\le\ell<1630$ ($\ell_b\simeq1530$), which receives lower weight in the analytical Gaussian covariance and is excluded by the $\ell<1000$ scale cut.

\begin{table*}[!tp]
    \centering
    \footnotesize
    \renewcommand{\arraystretch}{1.12}
    \caption{Tomographic and joint gravitational amplitudes at fixed $A_{\mathrm{IA}}=0.35$ (Equation~\eqref{eq:afit}, with $\eta_{\mathrm{IA}}=1.66$, $\Delta z_i=0$, and DES Y3 prior-mean $m_i$) and $B$-mode null tests. Detection significances denote $\sqrt{\max(\chi^2_{\mathrm{null}}-\chi^2_{\min},0)}$ against the zero-signal null $(0,0)$. The inverse simulation covariance is scaled by the Hartlap factor ($\alpha=0.814$ jointly and $\alpha=0.950$ per bin), whereas the analytical Gaussian and dedicated $B$-mode inverse covariances are used directly.}
    \label{tab:across_null}
    \begin{tabular}{@{}l@{\hspace{7pt}}c@{\hspace{7pt}}c@{\hspace{7pt}}c@{\hspace{7pt}}c@{\hspace{7pt}}c@{\hspace{7pt}}c@{\hspace{7pt}}c@{}}
        \hline
        Scope & $A_{\mathrm{cross}}$ (Sim) & Det. (Sim) & $\chi^2_{\min}/\mathrm{dof}$ (PTE) & $A_{\mathrm{cross}}$ (Gauss) & Det. (Gauss) & $A_B^{\mathrm{AKRA}}$ & $\chi^2_{\mathrm{null},B}/\mathrm{dof}$ (PTE) \\
        \hline
        Bin 1 ($\langle z\rangle=0.37$) & $0.628 \pm 0.255$ & $2.00\sigma$ & $3.92/8$ ($0.864$) & $0.650 \pm 0.223$ & $2.39\sigma$ & $-0.113 \pm 0.170$ & $4.52/9$ ($0.874$) \\
        Bin 2 ($\langle z\rangle=0.55$) & $0.941 \pm 0.132$ & $6.58\sigma$ & $6.50/8$ ($0.592$) & $0.957 \pm 0.126$ & $6.99\sigma$ & $+0.157 \pm 0.093$ & $11.73/9$ ($0.229$) \\
        Bin 3 ($\langle z\rangle=0.75$) & $0.900 \pm 0.078$ & $10.84\sigma$ & $6.41/8$ ($0.602$) & $0.904 \pm 0.083$ & $10.29\sigma$ & $-0.031 \pm 0.056$ & $13.02/9$ ($0.162$) \\
        Bin 4 ($\langle z\rangle=0.94$) & $1.057 \pm 0.067$ & $15.11\sigma$ & $18.44/8$ ($0.018$) & $1.031 \pm 0.071$ & $13.83\sigma$ & $+0.005 \pm 0.048$ & $9.67/9$ ($0.378$) \\
        \hline
        \textbf{All four bins}     & $\mathbf{1.006 \pm 0.056}$ & $\mathbf{17.13\sigma}$ & $\mathbf{41.29/35}$ ($\mathbf{0.215}$) & $0.969 \pm 0.058$ & $15.87\sigma$ & $+0.007 \pm 0.033$ & $39.11/36$ ($0.332$) \\
        \hline
    \end{tabular}
\end{table*}

\subsection{Joint \texorpdfstring{$(A_{\mathrm{cross}}, A_{\mathrm{IA}})$}{(Across, AIA)} Amplitude Constraints}
\label{sec:across_aia}

\begin{figure}[!htbp]
    \centering
    \includegraphics[width=0.96\columnwidth]{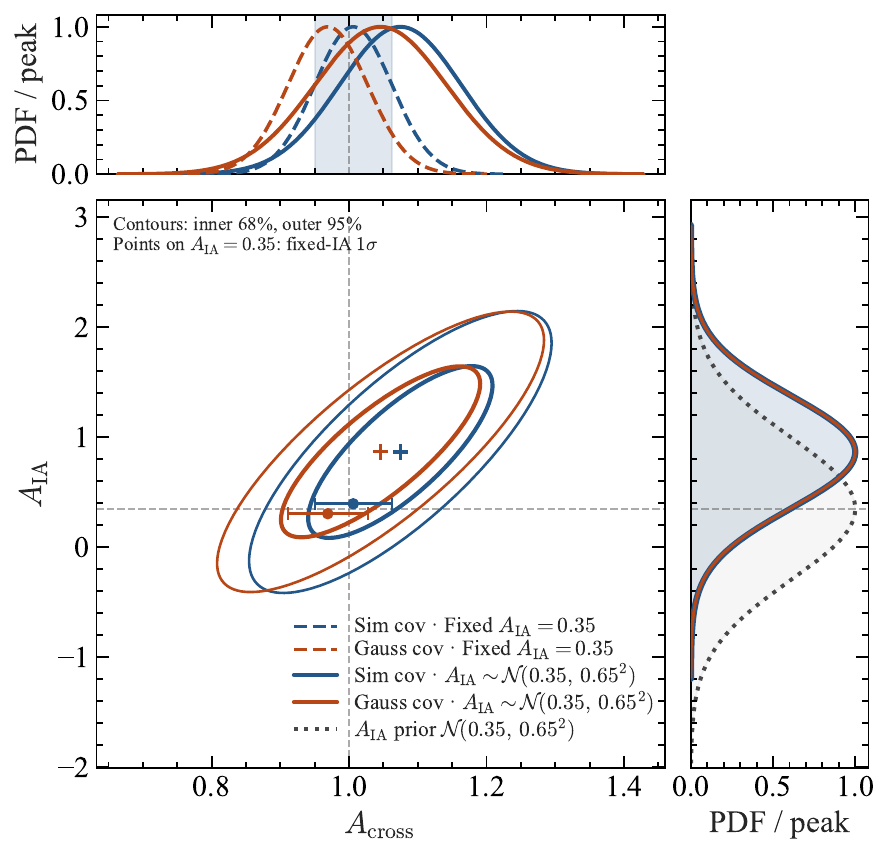}
    \caption{Fixed-cosmology joint constraints on $(A_{\mathrm{cross}},A_{\mathrm{IA}})$ at the \textit{Planck} 2018 reference cosmology with $\eta_{\mathrm{IA}}=1.66$, $\Delta z_i=0$, and DES Y3 prior-mean $m_i$. Solid contours enclose $68\%$ and $95\%$ credible regions under the fiducial Gaussian IA prior $A_{\mathrm{IA}}\sim\mathcal{N}(0.35,0.65^2)$ \citep{Shaikh2024} for the full simulation (blue) and analytical Gaussian (orange) covariances. Points with horizontal $1\sigma$ error bars along $A_{\mathrm{IA}}=0.35$ and dashed curves in the top panel show the corresponding fixed-$A_{\mathrm{IA}}=0.35$ conditional constraints; the dotted curve in the right panel shows the $A_{\mathrm{IA}}$ prior density.}
    \label{fig:across_aia_corner}
\end{figure}

To isolate the degeneracy between the gravitational lensing amplitude and intrinsic alignments prior to varying $(\Omega_{\mathrm m},S_8)$, we jointly fit $(A_{\mathrm{cross}},A_{\mathrm{IA}})$ at fixed \textit{Planck} 2018 cosmology via Equation~\eqref{eq:across_aia_post} under the fiducial Gaussian IA prior $A_{\mathrm{IA}}\sim\mathcal{N}(0.35,0.65^2)$ \citep{Shaikh2024}. Figure~\ref{fig:across_aia_corner} and Table~\ref{tab:across_aia} compare the resulting exact two-parameter posteriors against the fixed-IA fits for both the full simulation and analytical Gaussian covariances.

\begin{table*}[!tp]
    \centering
    \footnotesize
    \renewcommand{\arraystretch}{1.12}
    \caption{Fixed-cosmology four-bin amplitude constraints comparing fixed-$A_{\mathrm{IA}}$ fits and joint $(A_{\mathrm{cross}},A_{\mathrm{IA}})$ fits under the fiducial Gaussian IA prior $\mathcal{N}(0.35,0.65^2)$ \citep{Shaikh2024}, evaluated with the full simulation ($\alpha=0.814$) and analytical Gaussian ($\alpha=1$) covariances. All fits hold $\Omega_{\mathrm m}=0.3153$, $\sigma_8=0.8111$, $\eta_{\mathrm{IA}}=1.66$, $\Delta z_i=0$, and $m_i=\bar m_i^{\mathrm{DES\,Y3}}$ fixed. For Gaussian-prior fits, $\chi^2_{\mathrm{tot}}$ includes the $A_{\mathrm{IA}}$ prior penalty, and detection significance tests $(0,0)$ against the two-parameter likelihood minimum ($\mathrm{dof}=2$).}
    \label{tab:across_aia}
    \begin{tabular}{@{}llccccccc@{}}
        \hline
        Covariance & IA Prescription & $A_{\mathrm{cross}}$ & $A_{\mathrm{IA}}$ & $\rho$ & $\chi^2_{\mathrm{data}}$ & $\chi^2_{\mathrm{tot}}$ & dof (PTE) & Det. \\
        \hline
        Simulation & Fixed $A_{\mathrm{IA}}=0.35$ & $1.006 \pm 0.056$ & $0.35$ (fixed) & --- & $41.29$ & $41.29$ & $35$ ($0.215$) & $17.13\sigma$ \\
        Simulation & Fixed $A_{\mathrm{IA}}=0$ & $0.960 \pm 0.056$ & $0$ (fixed) & --- & $42.82$ & $42.82$ & $35$ ($0.171$) & $17.09\sigma$ \\
        Simulation & $A_{\mathrm{IA}}\sim\mathcal{N}(0.35,0.65^2)$ & $1.075 \pm 0.089$ & $0.866 \pm 0.515$ & $0.773$ & $39.66$ & $40.29$ & --- & $17.03\sigma$ \\
        \hline
        Gaussian & Fixed $A_{\mathrm{IA}}=0.35$ & $0.969 \pm 0.058$ & $0.35$ (fixed) & --- & $38.93$ & $38.93$ & $35$ ($0.297$) & $15.87\sigma$ \\
        Gaussian & Fixed $A_{\mathrm{IA}}=0$ & $0.917 \pm 0.058$ & $0$ (fixed) & --- & $40.48$ & $40.48$ & $35$ ($0.241$) & $15.82\sigma$ \\
        Gaussian & $A_{\mathrm{IA}}\sim\mathcal{N}(0.35,0.65^2)$ & $1.046 \pm 0.096$ & $0.867 \pm 0.513$ & $0.795$ & $37.27$ & $37.91$ & --- & $15.77\sigma$ \\
        \hline
    \end{tabular}
\end{table*}

Under the baseline simulation covariance, relaxing $A_{\mathrm{IA}}$ from fixed $0.35$ to the fiducial Gaussian IA prior yields $A_{\mathrm{cross}}=1.075\pm0.089$ and $A_{\mathrm{IA}}=0.866\pm0.515$, with a strong positive correlation $\rho=0.773$ (Figure~\ref{fig:across_aia_corner}). Because positive $A_{\mathrm{IA}}$ suppresses the cross-spectrum through the negative GI term, a larger $A_{\mathrm{IA}}$ requires a compensating increase in $A_{\mathrm{cross}}$. Freeing $A_{\mathrm{IA}}$ under the Gaussian prior therefore broadens $\sigma(A_{\mathrm{cross}})$ by a factor of $1.58$ ($0.056\to0.089$) while shifting the best-fit amplitude by $+0.068$ and reducing the data chi-square by $\Delta\chi^2_{\mathrm{data}}=1.63$ ($39.66$ vs.\ $41.29$). Both parameters remain within $1\sigma$ of the \textit{Planck} 2018 unity normalization ($0.84\sigma$) and the fiducial IA prior mean ($1.00\sigma$). Setting $A_{\mathrm{IA}}=0$ instead removes GI cancellation and lowers the fixed-IA amplitude to $A_{\mathrm{cross}}=0.960\pm0.056$ ($\chi^2_{\mathrm{data}}=42.82$, $\mathrm{PTE}=0.171$).

The analytical Gaussian covariance gives closely matching joint constraints, $A_{\mathrm{cross}}=1.046\pm0.096$ and $A_{\mathrm{IA}}=0.867\pm0.513$ ($\rho=0.795$), broadening $\sigma(A_{\mathrm{cross}})$ by a factor of $1.65$ relative to its fixed-IA value ($0.969\pm0.058$). The recovered $A_{\mathrm{IA}}$ posterior is virtually identical between the two covariances (right panel of Figure~\ref{fig:across_aia_corner}), while $A_{\mathrm{cross}}$ shifts downward by $0.029$ ($0.3\sigma$) due to the relative down-weighting of Bin~4 (Appendix~\ref{app:covariance}). Across tomographic splits under the simulation covariance with the Gaussian IA prior, the lower-redshift pair (Bins~1--2) yields $A_{\mathrm{cross}}=0.977\pm0.193$ ($A_{\mathrm{IA}}=0.626\pm0.619$) and the higher-redshift pair (Bins~3--4) yields $A_{\mathrm{cross}}=1.032\pm0.101$ ($A_{\mathrm{IA}}=0.615\pm0.622$); setting $m_i=0$ shifts $A_{\mathrm{cross}}$ downward by $\simeq3\%$ ($0.977\pm0.054$ fixed IA; $1.037\pm0.087$ Gaussian prior). Because this fixed-cosmology analysis holds $m_i$, $\Delta z_i$, and $\eta_{\mathrm{IA}}$ at their prior means without marginalizing over their calibration uncertainties, we next turn to the full emulator-accelerated $\Lambda\mathrm{CDM}$ MCMC fit in Section~\ref{sec:lcdm}, where all ten galaxy-lensing nuisance parameters are jointly marginalized.

\subsection{Baseline Constraints on \texorpdfstring{$\Lambda\mathrm{CDM}$}{LambdaCDM} Parameters}
\label{sec:lcdm}

\begin{figure*}[!tp]
    \centering
    \includegraphics[width=0.80\textwidth]{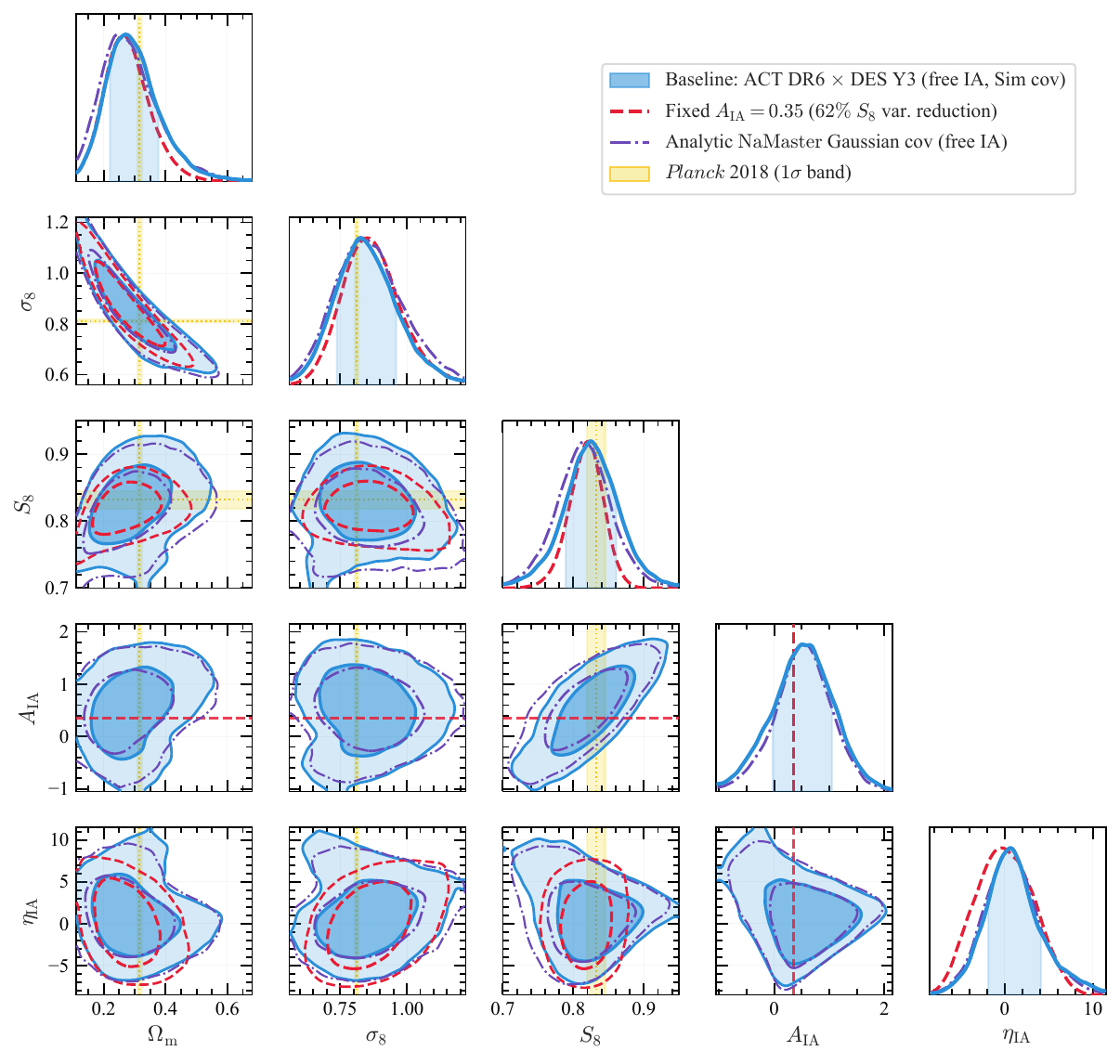}
    \caption{Joint marginalized posterior contours ($68\%$ and $95\%$ credible regions) for $(\Omega_{\mathrm m}, S_8, A_{\mathrm{IA}}, \eta_{\mathrm{IA}})$ in our baseline flat-$\Lambda\mathrm{CDM}$ fit. The strong positive $A_{\mathrm{IA}}$--$S_8$ degeneracy dominates the $S_8$ uncertainty, whereas $\eta_{\mathrm{IA}}$ remains nearly orthogonal to $S_8$.}
    \label{fig:contours}
\end{figure*}

\begin{figure*}[!tp]
    \centering
    \includegraphics[width=0.88\textwidth]{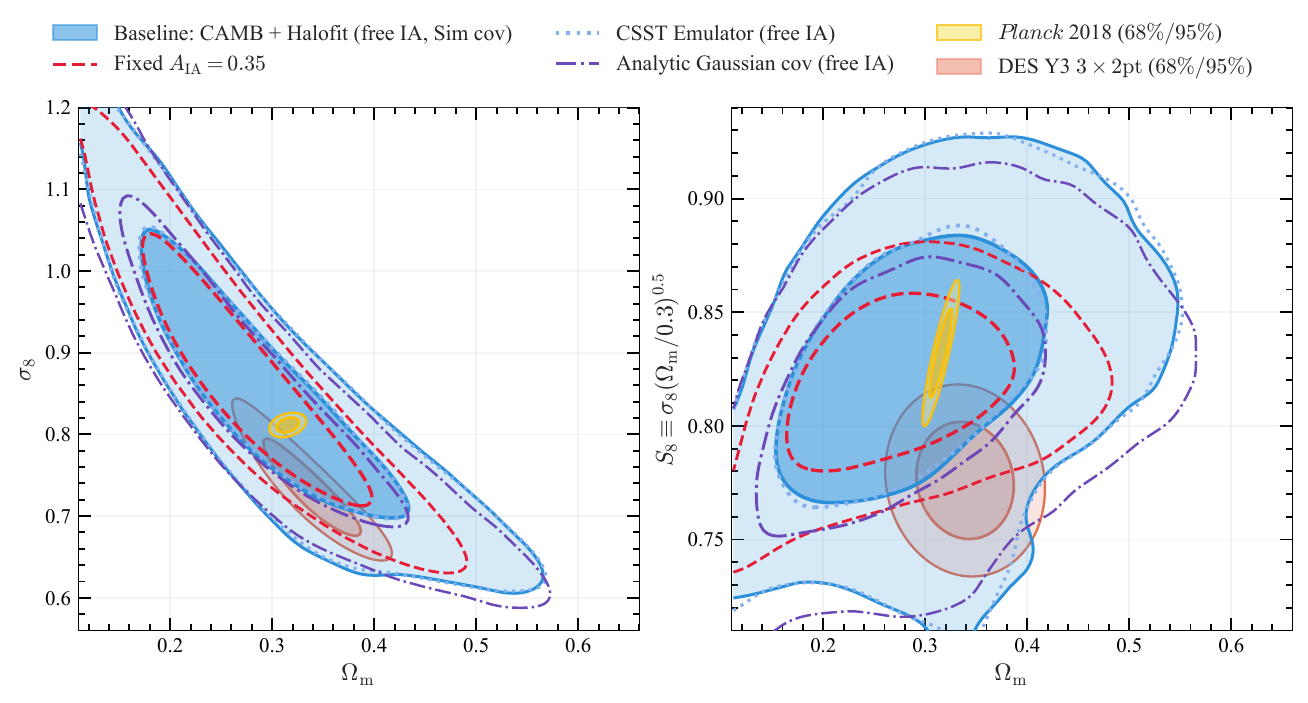}
    \caption{Marginalized $68\%$ and $95\%$ credible contours in the $(\Omega_{\mathrm m}, \sigma_8)$ and $(\Omega_{\mathrm m}, S_8)$ planes for \textsc{CAMB}+\textsc{Halofit} and the \textsc{CSST} Emulator, compared with \textit{Planck} 2018 primary CMB plus lensing \citep{Planck2020} and DES Y3 $3\times2\mathrm{pt}$ \citep{Abbott2022}. Both nonlinear matter prescriptions yield virtually identical posteriors aligned along nearly constant $S_8$.}
    \label{fig:om_s8_plane}
\end{figure*}

Table~\ref{tab:baseline_params} and Figures~\ref{fig:contours} and~\ref{fig:om_s8_plane} present our baseline flat-$\Lambda\mathrm{CDM}$ constraints from the joint four-bin fit with ten marginalized galaxy-lensing nuisance parameters, yielding a data chi-square at the MAP point of $\chi^2_{\mathrm{MAP}}=37.80$\footnote{Evaluated from the data likelihood alone at the MAP parameter vector, $\chi^2_{\mathrm{MAP}}=[\bm d-\bm t(\bm\theta_{\mathrm{MAP}})]^{\mathsf T}\bm\Psi[\bm d-\bm t(\bm\theta_{\mathrm{MAP}})]$, excluding the prior terms.} for $36$ bandpowers. We obtain
\begin{equation}
\begin{split}
 S_8 &= 0.825 \pm 0.039, \\
 \Omega_{\mathrm m} &= 0.288^{+0.093}_{-0.074}, \qquad
 \sigma_8 = 0.844^{+0.122}_{-0.108},
\end{split}
\label{eq:baseline_cosmo}
\end{equation}
corresponding to a $4.7\%$ fractional constraint on $S_8$. The intrinsic-alignment parameters are weakly constrained relative to their priors ($A_{\mathrm{IA}}=0.52^{+0.54}_{-0.59}$, $\eta_{\mathrm{IA}}=0.78^{+3.35}_{-2.82}$), and the photometric-redshift shifts $\Delta z_i$ and residual shear biases $m_i$ remain dominated by their DES Y3 calibration priors.

Physically, increasing $\Omega_{\mathrm m}$ amplifies both radial lensing kernels through the Poisson factor while simultaneously modifying the distance--redshift geometry, growth factor, and transfer function, whereas lowering $\sigma_8$ reduces the matter fluctuation amplitude and compensates for most of the resulting change in cross-power \citep{JainSeljak1997,Bartelmann2001}. The $(\Omega_{\mathrm m},\sigma_8)$ posterior therefore follows a narrow degeneracy along nearly constant $S_8$, while the weak residual constraint on $\Omega_{\mathrm m}$ derives mainly from the spectral tilt and relative amplitudes across tomographic bins (Figure~\ref{fig:om_s8_plane}).

At fixed $\Omega_{\mathrm m}$, $S_8\propto\sigma_8$ sets the linear matter-fluctuation amplitude, so the gravitational cross-spectrum scales as $C_\ell^{cG_i}\propto S_8^2$ on linear scales and slightly steeper in the nonlinear regime \citep{JainSeljak1997}. Near the fiducial cosmology, a fractional shift in $S_8$ therefore corresponds to roughly twice that shift in the gravitational amplitude, implying a conditional precision floor of $\sigma_A/(2\widehat A_{\mathrm{cross}})\simeq 2.8\%$ when the spectral shape and all nuisance parameters are fixed. Fixing only $A_{\mathrm{IA}}=0.35$ while marginalizing over $\Omega_{\mathrm m}$, $\eta_{\mathrm{IA}}$, and the calibrated $(\Delta z_i,m_i)$ achieves $2.9\%$ precision, nearly saturating this floor (with the small residual difference reflecting $\Omega_{\mathrm m}$ and shear-calibration marginalization). When $A_{\mathrm{IA}}$ is allowed to vary, the negative GI term introduced in Section~\ref{sec:systematics_theory} \citep{HallTaylor2014} can be compensated by a higher $S_8$ (with only $\Delta\chi^2_{\mathrm{MAP}}=0.95$ relative to fixing $A_{\mathrm{IA}}$), creating a strong positive correlation that broadens the $S_8$ uncertainty from $2.9\%$ to $4.7\%$ (Figure~\ref{fig:contours}, mirroring the fixed-cosmology $(A_{\mathrm{cross}},A_{\mathrm{IA}})$ broadening in Section~\ref{sec:across_aia}). By contrast, because the DES Y3 source distributions straddle the IA pivot redshift $z_0=0.62$, varying $\eta_{\mathrm{IA}}$ produces opposing shifts above and below $z_0$ that project weakly onto the common amplitude, leaving $\eta_{\mathrm{IA}}$ nearly orthogonal to $S_8$.

\subsection{Internal Consistency and Robustness Tests}
\label{sec:robustness}

\begin{figure*}[!tp]
    \centering
    \includegraphics[width=0.88\textwidth,height=0.76\textheight,keepaspectratio]{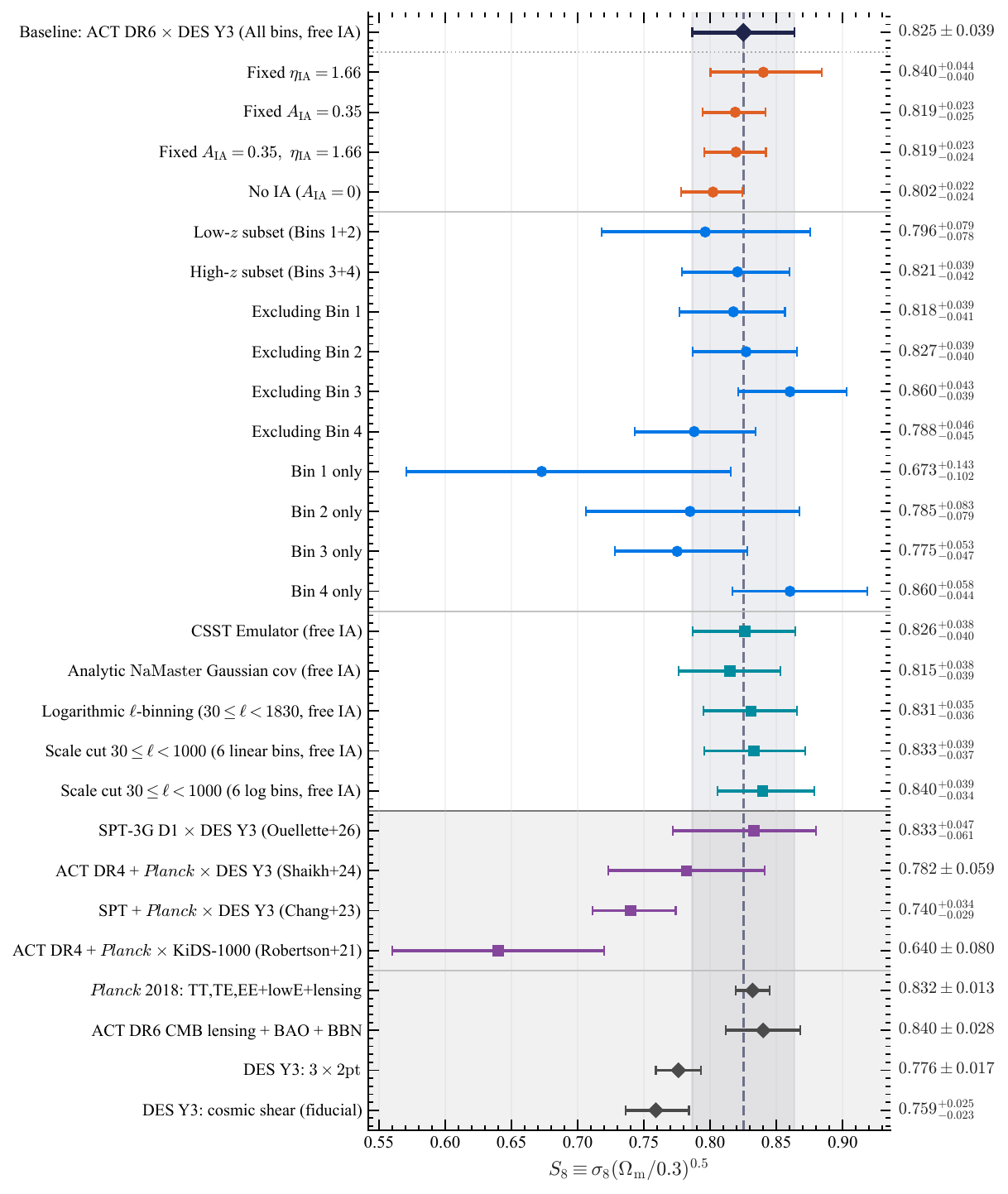}
    \caption{Summary of marginalized $68\%$ credible $S_8$ constraints across internal robustness tests and external measurements. All four-bin variants with free IA remain within $0.38\sigma_{\mathrm{base}}$ of the baseline, while fixing $A_{\mathrm{IA}}$ narrows $\sigma(S_8)$ to the conditional precision floor.}
    \label{fig:s8_all_cases}
\end{figure*}

To evaluate the stability of our cosmological inference, we perform five sets of internal checks covering IA assumptions, tomographic redshift splits, multipole cuts and binning, nonlinear matter power spectrum modeling, and covariance prescriptions (Figures~\ref{fig:s8_all_cases} and~\ref{fig:s8_pipeline_variants}, and Table~\ref{tab:robustness_summary}). Across all four-bin variants with both IA parameters free, the joint $S_8$ median shifts by at most $0.38\sigma_{\mathrm{base}}$, where $\sigma_{\mathrm{base}}=0.03853$ is the mean of the upper and lower baseline $68\%$ credible half-widths.

\subsubsection{Intrinsic Alignment Modeling}

To quantify how strongly the $A_{\mathrm{IA}}$--$S_8$ degeneracy broadens our clustering constraint, we compare matched fits with free and fixed $A_{\mathrm{IA}}$ (Table~\ref{tab:robustness_summary}). Fixing $A_{\mathrm{IA}}=0.35$ shifts the median modestly to $S_8=0.819^{+0.023}_{-0.025}$ ($-0.16\sigma_{\mathrm{base}}$) while tightening the fractional uncertainty from $4.7\%$ to $2.9\%$ (a $38\%$ reduction in uncertainty). Using the mean $68\%$ credible half-width $\bar{\sigma}=(\sigma_++\sigma_-)/2$ as a variance proxy, fixing the IA amplitude removes $62\%$ of the squared width:
\begin{equation}
\begin{split}
 f_{\mathrm{var}} &=
 1-\frac{\bar{\sigma}^{2}(S_8\mid A_{\mathrm{IA}}=0.35)}
         {\bar{\sigma}^{2}(S_8\mid A_{\mathrm{IA}}\ \mathrm{free})} \\
 &= 1 - \left(\frac{0.0237}{0.03853}\right)^2 \simeq 0.622.
\end{split}
\end{equation}
Consistent with the near-orthogonality of $\eta_{\mathrm{IA}}$ around the pivot $z_0=0.62$ (Equation~\eqref{eq:nla_amp}), fixing $\eta_{\mathrm{IA}}=1.66$ alone yields a comparable uncertainty ($S_8=0.840^{+0.044}_{-0.040}$, $+0.39\sigma_{\mathrm{base}}$), and fixing both $A_{\mathrm{IA}}$ and $\eta_{\mathrm{IA}}$ leaves the $S_8$ width nearly identical to fixing $A_{\mathrm{IA}}$ alone. Setting $A_{\mathrm{IA}}=0$ removes GI cancellation altogether and therefore lowers the preferred amplitude to $S_8=0.802^{+0.022}_{-0.024}$ ($-0.59\sigma_{\mathrm{base}}$).

\subsubsection{Tomographic Redshift Consistency}

Because Bins~3 and~4 overlap most strongly with the CMB lensing kernel, fitting only this high-redshift pair recovers nearly the full four-bin precision ($S_8=0.821^{+0.039}_{-0.042}$, $-0.11\sigma_{\mathrm{base}}$). The lower-redshift pair (Bins~1 and~2) probes closer lens distances and distinct source populations, offering a check on redshift-dependent calibration and IA evolution. Its constraint ($S_8=0.796^{+0.079}_{-0.078}$) agrees with the high-redshift pair within $0.3\sigma$ using quadrature-summed marginal errors (Figure~\ref{fig:s8_pipeline_variants}a). In single-bin fits, Bin~1 carries the weakest cross-signal and admits a wide range of cosmological and IA amplitudes, whereas omitting any single bin shifts the joint $S_8$ median by less than one baseline half-width (Table~\ref{tab:robustness_summary}).

\subsubsection{Multipole Scale Cuts and Logarithmic Binning}
\label{sec:scalecut_binning}

Because $k_\perp=(\ell+1/2)/\chi$ increases with multipole at fixed lens distance (Figure~\ref{fig:pipeline}a), restricting the analysis to $30\le\ell<1000$ reduces sensitivity to small-scale nonlinear clustering, baryonic feedback, IA modeling, and potential extragalactic foreground residuals, while also excluding the localized upward fluctuation in Bin~4. Owing to the larger noise at $\ell\ge1000$, the removed bands carry limited statistical weight: applying the $\ell<1000$ cut shifts the joint $S_8$ median by $+0.21\sigma_{\mathrm{base}}$ under linear binning and by $+0.23\sigma_{\mathrm{base}}$ within logarithmic binning (giving a combined shift of $+0.38\sigma_{\mathrm{base}}$ relative to the linear baseline), while the credible half-widths across all scale-cut and binning variants remain $91\%\text{--}99\%$ of the baseline.

\begin{figure*}[!tp]
    \centering
    \includegraphics[width=0.86\textwidth]{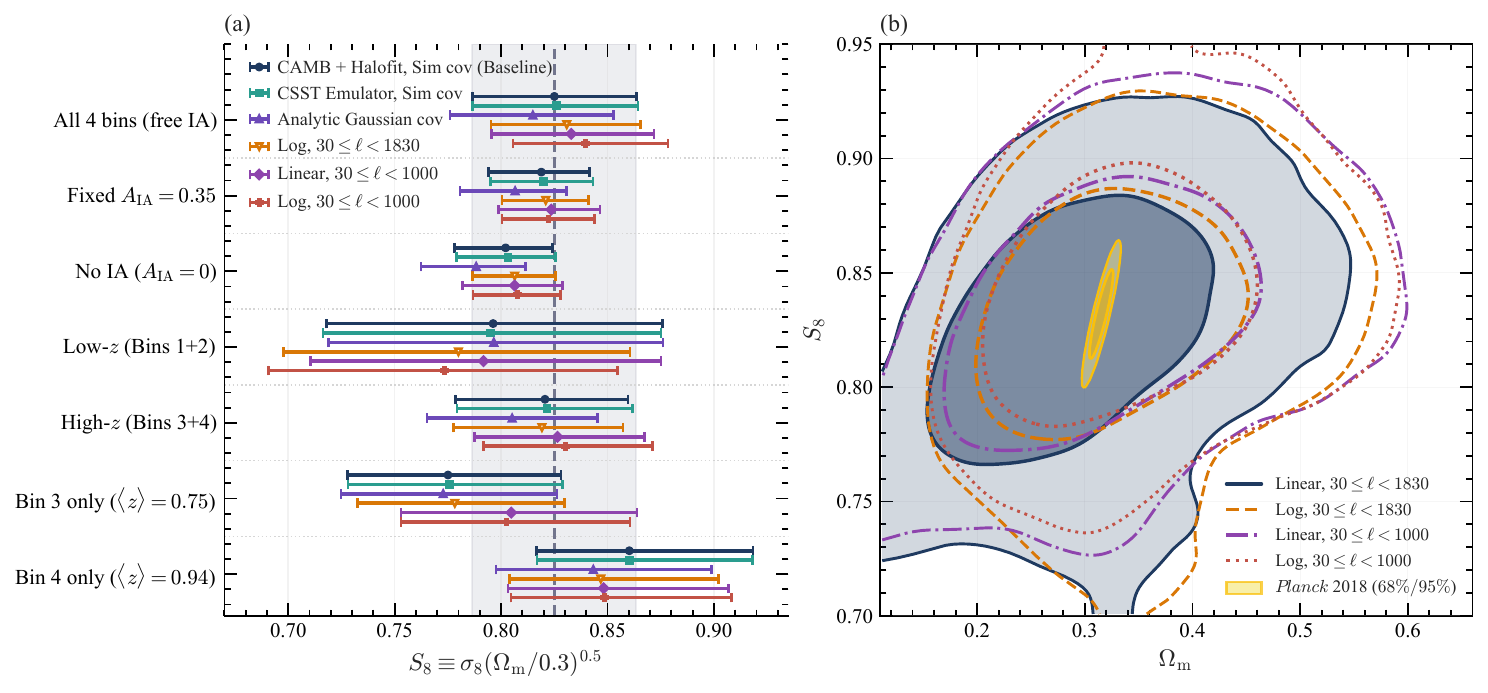}
    \caption{Sensitivity of cosmological constraints to modeling choices, multipole cuts, and binning. (a) Comparison of $68\%$ credible $S_8$ intervals across nonlinear matter prescriptions, covariance estimators, redshift splits, and scale cuts. (b) Corresponding $(\Omega_{\mathrm m}, S_8)$ contours under linear and logarithmic binning for $\ell<1830$ and $\ell<1000$, showing slightly higher preferred $\Omega_{\mathrm m}$ under logarithmic binning at nearly unchanged $S_8$.}
    \label{fig:s8_pipeline_variants}
\end{figure*}

Logarithmic binning resolves the spectral shape more finely at low $\ell$, where the signal-to-noise ratio is highest. With matched bandpower windows and covariances, this finer low-$\ell$ sampling reduces the fixed-IA template-amplitude uncertainty $\sigma_A$ by $7\%\text{--}9\%$ across both multipole ranges ($A_{\mathrm{cross}}=0.999\pm0.051$ for $\ell<1830$ and $1.004\pm0.054$ for $\ell<1000$, vs.\ $1.014\pm0.058$ for conservative linear bins) and alters the shape information in the cosmological fit, favoring slightly higher $\Omega_{\mathrm m}$ at nearly fixed $S_8$ and bringing the $\ell<1830$ posterior closer to the \textit{Planck} 2018 locus in the $(\Omega_{\mathrm m},S_8)$ plane (while $\ell<1000$ shifts slightly past $\Omega_{\mathrm m}=0.3153$; Figure~\ref{fig:s8_pipeline_variants}b). Because the corresponding $S_8$ shifts are smaller when $A_{\mathrm{IA}}=0$ (Figure~\ref{fig:s8_pipeline_variants}a), part of the mild response to multipole selection arises through the GI degeneracy.

\subsubsection{Nonlinear Matter Power Spectrum Modeling}
\label{sec:nl_tests}

To test sensitivity to the nonlinear matter power spectrum, we replace \textsc{CAMB}+\textsc{Halofit} with the \textsc{CSST} Emulator (Section~\ref{sec:likelihood}) at fixed simulation covariance and priors. At each multipole, projection through the broad lensing kernels averages over a wide range of physical wavenumbers, smoothing scale-dependent differences in $P_{\mathrm m}(k,z)$, while larger noise at high $\ell$ down-weights the smallest scales where nonlinear prescriptions diverge most. Consequently, switching to the \textsc{CSST} Emulator shifts $S_8$ by $\lesssim 0.03\sigma_{\mathrm{base}}$ across all matched four-bin and redshift-split fits, including the lower-redshift bins that weight larger $k_\perp$ at fixed $\ell$ (Table~\ref{tab:robustness_summary} and Figure~\ref{fig:s8_pipeline_variants}a). This stability is consistent with the insensitivity observed under the $\ell<1000$ scale cut.

\begin{table*}[!tp]
\centering
\footnotesize
\renewcommand{\arraystretch}{1.06}
\caption{Cosmological constraints across internal robustness variants. Shifts $\Delta S_8/\sigma_{\mathrm{base}}$ are computed from the unrounded baseline median and the mean baseline $68\%$ credible half-width $\sigma_{\mathrm{base}}=0.03853$. Because all variants reuse the same sky maps, these shifts quantify sensitivity to modeling choices and sample selection. The \textsc{CSST} Emulator tests hold the simulation covariance fixed, and the analytical Gaussian covariance tests hold the baseline matter spectrum fixed.}
\label{tab:robustness_summary}
\resizebox{\textwidth}{!}{%
\begin{tabular}{@{}llcccc@{}}
\hline
Category & Analysis Variant & $p$ ($\alpha$) & $\Omega_{\mathrm m}$ & $S_8$ & $\Delta S_8/\sigma_{\mathrm{base}}$ \\
\hline
\textbf{Baseline} & \textbf{All four bins, free IA (simulation covariance, $\chi^2_{\mathrm{MAP}}=37.80$)} & $36$ ($0.814$) & $\mathbf{0.288^{+0.093}_{-0.074}}$ & $\mathbf{0.825\pm0.039}$ & $0.00$ \\
\hline
IA modeling & Fixed $\eta_{\mathrm{IA}}=1.66$ ($\chi^2_{\mathrm{MAP}}=38.47$) & $36$ ($0.814$) & $0.287^{+0.096}_{-0.072}$ & $0.840^{+0.044}_{-0.040}$ & $+0.39$ \\
& Fixed $A_{\mathrm{IA}}=0.35$ ($\chi^2_{\mathrm{MAP}}=38.75$) & $36$ ($0.814$) & $0.272^{+0.078}_{-0.065}$ & $0.819^{+0.023}_{-0.025}$ & $-0.16$ \\
& Fixed $A_{\mathrm{IA}}=0.35,\ \eta_{\mathrm{IA}}=1.66$ ($\chi^2_{\mathrm{MAP}}=38.99$) & $36$ ($0.814$) & $0.264^{+0.071}_{-0.060}$ & $0.819^{+0.023}_{-0.024}$ & $-0.14$ \\
& $A_{\mathrm{IA}}=0$ ($\chi^2_{\mathrm{MAP}}=40.26$) & $36$ ($0.814$) & $0.251^{+0.064}_{-0.057}$ & $0.802^{+0.022}_{-0.024}$ & $-0.59$ \\
\hline
Tomographic splits & Lower redshift (Bins~1 and~2) & $18$ ($0.905$) & $0.400^{+0.261}_{-0.181}$ & $0.796^{+0.079}_{-0.078}$ & $-0.75$ \\
& Higher redshift (Bins~3 and~4) & $18$ ($0.905$) & $0.298^{+0.103}_{-0.086}$ & $0.821^{+0.039}_{-0.042}$ & $-0.11$ \\
& Excluding Bin~1 & $27$ ($0.859$) & $0.307^{+0.101}_{-0.079}$ & $0.818^{+0.039}_{-0.041}$ & $-0.19$ \\
& Excluding Bin~2 & $27$ ($0.859$) & $0.272^{+0.096}_{-0.080}$ & $0.827^{+0.039}_{-0.040}$ & $+0.05$ \\
& Excluding Bin~3 & $27$ ($0.859$) & $0.355^{+0.121}_{-0.093}$ & $0.860^{+0.043}_{-0.039}$ & $+0.91$ \\
& Excluding Bin~4 & $27$ ($0.859$) & $0.263^{+0.161}_{-0.097}$ & $0.788^{+0.046}_{-0.045}$ & $-0.96$ \\
& Bin~1 & $9$ ($0.950$) & $0.468^{+0.272}_{-0.241}$ & $0.673^{+0.143}_{-0.102}$ & $-3.95$ \\
& Bin~2 & $9$ ($0.950$) & $0.434^{+0.263}_{-0.201}$ & $0.785^{+0.083}_{-0.079}$ & $-1.04$ \\
& Bin~3 & $9$ ($0.950$) & $0.289^{+0.217}_{-0.127}$ & $0.775^{+0.053}_{-0.047}$ & $-1.30$ \\
& Bin~4 & $9$ ($0.950$) & $0.422^{+0.152}_{-0.115}$ & $0.860^{+0.058}_{-0.044}$ & $+0.91$ \\
\hline
Scale cut \& binning & Logarithmic binning ($30 \le \ell < 1830$, free IA) & $36$ ($0.814$) & $0.322^{+0.089}_{-0.067}$ & $0.831^{+0.035}_{-0.036}$ & $+0.15$ \\
& Scale cut $30 \le \ell < 1000$ (linear, free IA) & $24$ ($0.874$) & $0.313^{+0.108}_{-0.082}$ & $0.833^{+0.039}_{-0.037}$ & $+0.21$ \\
& Scale cut $30 \le \ell < 1000$ (logarithmic, free IA) & $24$ ($0.874$) & $0.332^{+0.095}_{-0.072}$ & $0.840^{+0.039}_{-0.034}$ & $+0.38$ \\
\hline
Nonlinear $P_{\mathrm m}$ & \textsc{CSST} Emulator (free IA) & $36$ ($0.814$) & $0.290^{+0.092}_{-0.077}$ & $0.826^{+0.038}_{-0.040}$ & $+0.03$ \\
& \textsc{CSST} Emulator ($A_{\mathrm{IA}}=0$) & $36$ ($0.814$) & $0.252^{+0.065}_{-0.056}$ & $0.803^{+0.022}_{-0.024}$ & $-0.57$ \\
& Lower redshift (Bins~1 and~2, free IA) & $18$ ($0.905$) & $0.402^{+0.265}_{-0.182}$ & $0.795^{+0.080}_{-0.079}$ & $-0.78$ \\
& Higher redshift (Bins~3 and~4, free IA) & $18$ ($0.905$) & $0.302^{+0.102}_{-0.089}$ & $0.822^{+0.040}_{-0.042}$ & $-0.09$ \\
\hline
Covariance matrix & Gaussian covariance (free IA) & $36$ ($1.000$) & $0.277^{+0.103}_{-0.079}$ & $0.815^{+0.038}_{-0.039}$ & $-0.26$ \\
& Gaussian covariance ($A_{\mathrm{IA}}=0$) & $36$ ($1.000$) & $0.241^{+0.075}_{-0.062}$ & $0.788^{+0.023}_{-0.026}$ & $-0.95$ \\
& Lower redshift (Bins~1 and~2, free IA) & $18$ ($1.000$) & $0.423^{+0.264}_{-0.196}$ & $0.797^{+0.079}_{-0.078}$ & $-0.74$ \\
& Higher redshift (Bins~3 and~4, free IA) & $18$ ($1.000$) & $0.287^{+0.109}_{-0.090}$ & $0.805\pm0.040$ & $-0.52$ \\
& Bin~3 (free IA) & $9$ ($1.000$) & $0.260^{+0.183}_{-0.107}$ & $0.773^{+0.054}_{-0.048}$ & $-1.35$ \\
& Bin~4 (free IA) & $9$ ($1.000$) & $0.393^{+0.160}_{-0.123}$ & $0.843^{+0.056}_{-0.046}$ & $+0.47$ \\
\hline
\end{tabular}%
}
\end{table*}

\subsubsection{Covariance Matrix Prescription}
\label{sec:cov_tests}

Because the analytical Gaussian covariance from \textsc{NaMaster} uses the measured data auto-spectra, it automatically captures the redshift dependence of the calibrated shape noise: dividing galaxy ellipticities by the smaller mean \textsc{METACALIBRATION} response $\bar R_i$ at higher redshift increases the calibrated dispersion in Bin~4, whereas the mocks adopt a uniform $\sigma_e=0.26$ across all bins (Appendix~\ref{app:covariance}). The resulting relative down-weighting of Bin~4 reduces the difference between the single-bin medians of Bins~3 and~4 from $1.19\sigma$ to $0.98\sigma$, and shifts the joint four-bin median by $-0.26\sigma_{\mathrm{base}}$ to $S_8=0.815^{+0.038}_{-0.039}$ toward the lower Bin~3 value. The overall $S_8$ precision remains essentially unchanged because Bins~3 and~4 continue to dominate the kernel overlap (Figure~\ref{fig:s8_pipeline_variants}a).

\subsection{Comparison with External Measurements}
\label{sec:lit_comp}

Because the CMB lensing kernel weights more distant foreground matter than optical cosmic shear alone, its overlap with the DES Y3 source kernels focuses sensitivity at intermediate redshifts ($z\sim0.3\text{--}1$, peaking around $z\sim0.5\text{--}0.8$). This weighting enables a direct comparison of intermediate-redshift structure growth with early-universe and CMB-lensing predictions from \textit{Planck} 2018 primary CMB plus lensing \citep{Planck2020} and ACT DR6 CMB lensing combined with baryon acoustic oscillations (BAO) and a big bang nucleosynthesis (BBN) prior \citep{Madhavacheril2024}. Our baseline constraint agrees with both within $0.32\sigma$ and lies less than $1.5\sigma$ above the fiducial DES Y3 optical lensing and $3\times2\mathrm{pt}$ results \citep{Abbott2022,Amon2022,Secco2022} when expressed in units of quadrature-summed marginal errors. These separations are descriptive because several measurements share ACT or DES Y3 data (Figures~\ref{fig:om_s8_plane} and~\ref{fig:s8_all_cases}). As qualitative context from a complementary optical probe, this agreement with \textit{Planck} also aligns with recent galaxy--galaxy lensing modeling showing that improved galaxy--halo connection prescriptions alleviate the ``lensing is low'' tension at overlapping redshifts \citep{Luo2025PAC8}.

We also note that, at fixed IA, the lowest source-redshift bin exhibits a mildly lower, though statistically consistent, amplitude ($A_{\mathrm{cross}}=0.628\pm0.255$; Table~\ref{tab:across_null}, about $1.5\sigma$ below unity), while the $S_8$ constraint from Bins~1 and~2 agrees with that from Bins~3 and~4 (Figure~\ref{fig:s8_pipeline_variants}a). Although compatible with a modest statistical fluctuation, a suppressed low-redshift signal could also reflect extended foreground underdensities (cosmic voids) lowering the locally sampled matter power within the survey footprint \citep{DemirbozanVoids2024}, a possibility that can be tested directly by comparing the Bin~1 bandpowers against mocks conditioned on the foreground density field or by cross-correlating the AKRA~3.0 convergence maps with foreground void catalogues.

Residual tSZ distortions from hot gas in galaxy clusters that also lens DES source galaxies can bias CMB--galaxy lensing cross-spectra if left unmitigated in the CMB lensing reconstruction. In ACT DR6, point-source and cluster subtraction combined with a profile-hardened temperature estimator suppress tSZ bias \citep{MacCrann2024}, allowing us to retain smaller angular scales than earlier analyses using non-deprojected maps, comparable to frequency-cleaned cross-correlations \citep{Robertson2021,Chang2023}. Furthermore, the roughly eightfold increase in weighted overlap area from ACT DR4 to ACT DR6 substantially expands the number of sampled foreground modes, contributing to a $34\%$ reduction in the $S_8$ credible half-width relative to the harmonic-space ACT DR4 + \textit{Planck} $\times$ DES Y3 analysis \citep{Shaikh2024}. Finally, our consistency with SPT-3G D1 $\times$ DES Y3 provides an encouraging cross-check using an independently reconstructed CMB lensing map \citep{Ouellette2026}.

\begin{figure*}[!tp]
    \centering
    \includegraphics[width=0.94\textwidth]{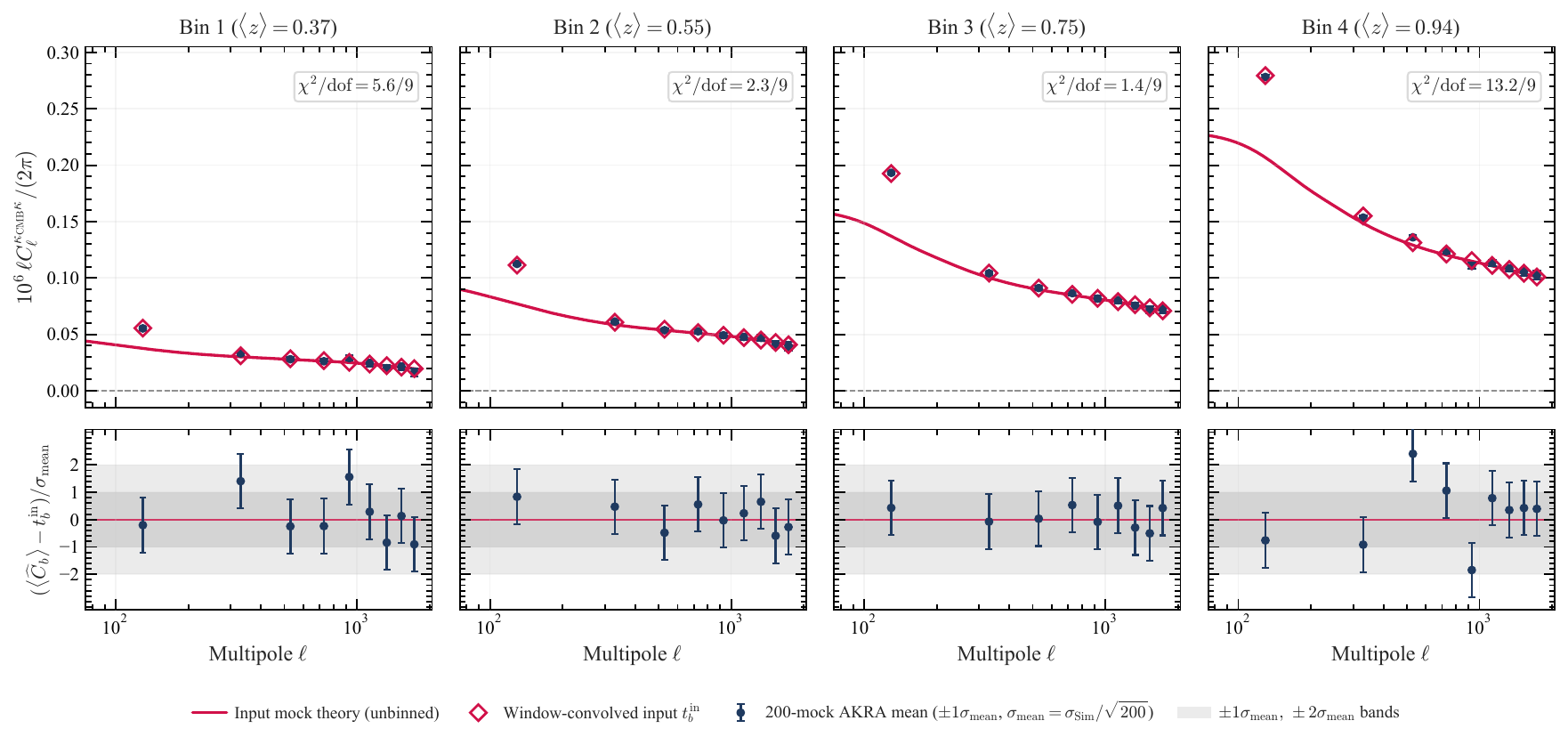}
    \caption{Recovery of the input cross-spectra in mocks. After matching the band-effective HEALPix pixel window, the mean of the 200 correlated inverse-Gaussianization + AKRA~3.0 mocks agrees with $t_b^{\mathrm{in}}$ at $\chi^2/\mathrm{dof}=31.12/36$ ($\mathrm{PTE}=0.70$), using $\sigma_{\mathrm{mean}}=\sigma_{\mathrm{Sim}}/\sqrt{200}$. Stronger kernel overlap increases the signal by $\sim5\times$ at comparable shape noise, so the fractional $\pm1\sigma_{\mathrm{mean}}$ half-width narrows from $2.2\%\text{--}18.8\%$ (median $9.5\%$) in Bin~1 to $0.6\%\text{--}3.9\%$ (median $2.2\%$) in Bin~4, with corresponding $\pm2\sigma_{\mathrm{mean}}$ ranges of $4.3\%\text{--}37.5\%$ and $1.2\%\text{--}7.7\%$. The largest pull, $+2.41\sigma_{\mathrm{mean}}$ in Bin~4 at $\ell_b\simeq530$, corresponds to $+3.6\%$ of $t_b^{\mathrm{in}}$ or $0.17\sigma_{\mathrm{Sim}}$.}
    \label{fig:mock_recovery}
\end{figure*}

\section{Conclusions and Scientific Outlook}
\label{sec:conclusions}

As the first study in our series on cosmology with AKRA mass maps, we have established an end-to-end curved-sky cross-correlation between ACT DR6 CMB lensing and tomographic DES Y3 weak-lensing convergence maps reconstructed with AKRA~3.0. Mock simulations confirm unbiased cross-spectrum recovery, and the parity-odd $B$-mode cross-spectra are consistent with zero. From the observed data, the joint four-bin fit yields a baseline flat-$\Lambda\mathrm{CDM}$ constraint of $S_8 = 0.825 \pm 0.039$, in agreement with \textit{Planck} 2018 and independent CMB and optical lensing probes at intermediate redshifts. Most of the constraining power comes from the higher-redshift source bins, and the inferred amplitude is insensitive to covariance estimates, multipole cuts, binning choices, and nonlinear matter power spectrum models. The dominant limitation on the clustering constraint is instead astrophysical, driven by the strong degeneracy between $S_8$ and intrinsic galaxy alignments.

Improving on this baseline constraint requires breaking the degeneracies among $S_8$, intrinsic alignment, and multiplicative shear calibration. Because intrinsic alignments are localized to the source redshift distribution whereas lensing integrates foreground matter along the line of sight, combining $C_\ell^{ci}$ with tomographic weak-lensing convergence auto- and cross-spectra from the same AKRA~3.0 maps can further improve the constraining power and partially mitigate the $A_{\mathrm{IA}}$--$S_8$ degeneracy. Future analyses can also incorporate source position--shape self-calibration \citep{YaoSelfCal2023}, external luminosity--color alignment measurements \citep{SamuroffIA2023}, and extended alignment models such as TATT \citep{Secco2022} to better constrain intrinsic alignments. Including the CMB lensing auto-spectrum simultaneously anchors the overall clustering amplitude independently of optical shear bias $m_i$ \citep{Schaan2017,Abbott2023}, although broad kernel overlap still limits the number of independent growth modes \citep{GarciaGrowth2021}. Geometric lensing ratios with narrow foreground galaxy slices provide an additional way to constrain $m_i$ \citep{MiyatakeRatios2017,PratRatios2019,PratSanchezRatios2026}.

The prior-free curved-sky convergence maps from AKRA~3.0 place cosmic shear on the same spherical scalar basis as CMB lensing, galaxy overdensity, and other projected cosmological tracers. With their reliability established here, these maps provide a common foundation for subsequent studies in this series. At the two-point level, combining the same mass maps with galaxy clustering, CMB lensing, and thermal Sunyaev--Zel'dovich probes enables joint $n\times2\mathrm{pt}$ inference, tests of gravity via the $E_G$ statistic \citep{Zhang2007}, and future small-scale separation of tSZ residuals from baryonic matter suppression, building on temperature- versus polarization-based lensing reconstructions \citep{MacCrann2024,Ouellette2026} and spin-0 Compton-$y$ maps \citep{PandeyPressure}.
Beyond two-point statistics, the mass maps directly enable higher-order and field-level probes of non-Gaussian structure in the weak-lensing convergence field itself. Because AKRA~3.0 imposes no cosmological power-spectrum or morphological prior, the reconstructed tomographic maps retain non-Gaussian features without prior-induced distortion, supporting map-level measurements of one-point probability distribution functions and higher-order moments \citep{AKRA_HSC}, convergence peak and minimum counts \citep{Fan2010,Shan2018,Zurcher2022}, convergence bispectra complementing cosmic-shear three-point correlations \citep{GebauerShear2026}, and field-level or simulation-based inference \citep{Zhou2024,Zeghal2025}. Extending these map-level observables to joint CMB--galaxy lensing analyses further enables squeezed mixed bispectra, where distinct redshift bins or disjoint shape subsamples avoid same-map shape-noise bias, complementing projected galaxy bispectra \citep{HarscouetMixed2026}. Similarly, stacking $\kappa_{\mathrm{CMB}}$ on peaks and troughs of smoothed AKRA~3.0 convergence maps relative to matched Gaussian mocks extends galaxy-centered stacks \citep{DemirbozanVoids2024} to test whether both lensing channels trace the same non-Gaussian projected mass structures.

Looking ahead to Stage-IV surveys combining Rubin Observatory LSST, \textit{Euclid}, \textit{Roman}, and CSST with Simons Observatory and CMB-S4, the prior-free curved-sky convergence maps from AKRA~3.0 provide a common scalar bridge across these two-point, higher-order, and field-level directions. Together with multi-probe calibration and non-Gaussian map statistics, this framework establishes a unified path from wide-field mass mapping to precision cosmology.

\section*{Data availability statement}
The ACT DR6 CMB lensing products and DES Y3 shear catalogue used in this work are publicly available from their respective collaborations. The reconstructed DES Y3 tomographic weak-lensing convergence ($\kappa$) maps will be made publicly available upon publication. The AKRA validation code is publicly available on GitHub at \url{https://github.com/shiyuan-1/akra_series/}. The mock simulation data are available upon reasonable request to Zhao Chen, and the covariance matrices used in this analysis are available upon reasonable request to corresponding author.

\section*{Acknowledgements}
YS acknowledges support from the National Natural Science Foundation of China under Grant Number 12503004,  the Shanghai Post-doctoral Excellence Program,  and the Yangyang Development Fund.
HYS acknowledges the support from NSFC of China under grant 11973070, the Shanghai Committee of Science and Technology grant No. 19ZR1466600 and Key Research Program of Frontier Sciences, CAS, Grant No. ZDBS-LY-7013. 
ZC acknowledges support from the Shanghai Post-doctoral Excellence Program,  and the Yangyang Development Fund.
PJZ acknowledges the support of the National Key R\&D Program of China (2023YFA1607800, 2023YFA1607801), and the Fundamental Research Funds for the Central Universities. 
JQ acknowledges the support from NSFC (Grant No. 12603012).
JY acknowledges the support from NSFC (Grant No. 12573006) and the State Key Laboratory of Dark Matter Physics (DMEP2615). 
YY acknowledges the support of the National Key R\&D Program of China (2023YFA1607802) and NSFC (Grant No. 12595311).

\appendix

\section{Physical Scales and Analysis Pipeline}
\label{app:pipeline}

\begin{figure*}[!tp]
    \centering
    \includegraphics[width=0.96\textwidth]{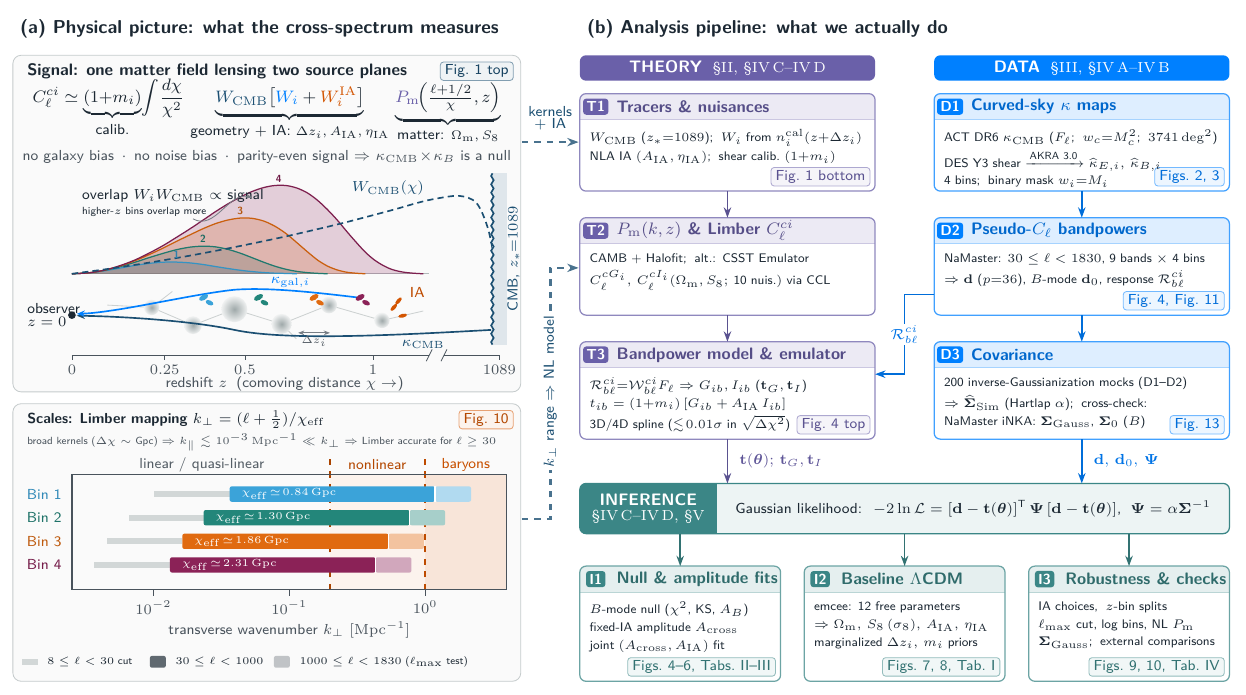}
    \caption{Physical scales and analysis pipeline. (a) The lensing-kernel overlap identifies the shared foreground, while $k_\perp=(\ell+1/2)/\chi$ relates angular and transverse scales. Assignments based on an effective distance are illustrative, as each bin integrates over a broad range of distances and wavenumbers. (b) The bandpower response maps the theoretical cross-spectra onto the measured bands, and their joint covariance supplies the statistical weights for amplitude fits and cosmological inference.}
    \label{fig:pipeline}
\end{figure*}

Figure~\ref{fig:pipeline} summarizes the characteristic transverse physical scales probed by the four DES~Y3 tomographic bins and the end-to-end forward-modeling and inference pipeline used in this work.

\section{End-to-End Mock Cross-Spectrum Validation}
\label{app:reconstruction}

To test the full ACT DR6 $\times$ DES Y3 cross-bandpower estimator, we extend the map-level AKRA~3.0 tests of \citet{AKRA3} using the mocks in Section~\ref{sec:covariance}. Foreground matter lenses both the CMB and the source galaxies, generating the input cross-spectrum. Galaxy shape noise and CMB lensing reconstruction noise are independent, so they increase the scatter without changing the expected cross-spectrum. After conversion to shear, masked map reconstruction, ACT window weighting, and \textsc{NaMaster} decoupling, we compare the ensemble mean with the input to check the combined response of these steps.

Binning the galaxy catalogue into HEALPix pixels smooths the shear over each pixel. The data workspaces deconvolve the corresponding pixel window, so applying them to mock fields sampled at pixel centers boosts the mock signal toward high $\ell$, where the window is smaller. To undo this boost, we multiply the decoupled mock bandpowers by the cosmology-independent, band-effective pixel window
\begin{equation*}
w_{\mathrm{pix},b} =
 \frac{\sum_\ell \mathcal R_{b\ell}^{ci} w_{\mathrm{pix},\ell}}
 {\sum_\ell \mathcal R_{b\ell}^{ci}}.
\end{equation*}
We compute the reference $t_b^{\mathrm{in}}$ by convolving the input spectrum with the same bandpower response. The convolution matters most in the first band because the input spectrum falls steeply there, so its value at the band center is a poor approximation to the weighted average.

For an unbiased estimator, the ensemble-mean pull $z_{\mathrm{mean},b}=(\langle\widehat C_b\rangle-t_b^{\mathrm{in}})/\sigma_{\mathrm{mean}}$ is approximately $\mathcal N(0,1)$ in every source bin because each difference is divided by its own standard error. With the within-bin covariance included, nine bandpowers give a $\chi^2$ with mean $9$ and standard deviation $\sqrt{18}\simeq4.2$ in the Gaussian approximation. The fractional precision of mock recovery is $\sigma_{\mathrm{mean}}/t_b^{\mathrm{in}}$. This ratio is typically smaller by a factor of $4\text{--}5$ in Bin~4 than in Bin~1 because greater overlap with the CMB lensing kernel raises the cross-signal while the noise remains comparable (Figure~\ref{fig:mock_recovery}).

\needspace{5\baselineskip}
\section{Tomographic Covariance Structure and Analytical Comparison}
\label{app:covariance}

\begin{figure*}[!tp]
    \centering
    \includegraphics[width=0.94\textwidth,height=0.76\textheight,keepaspectratio]{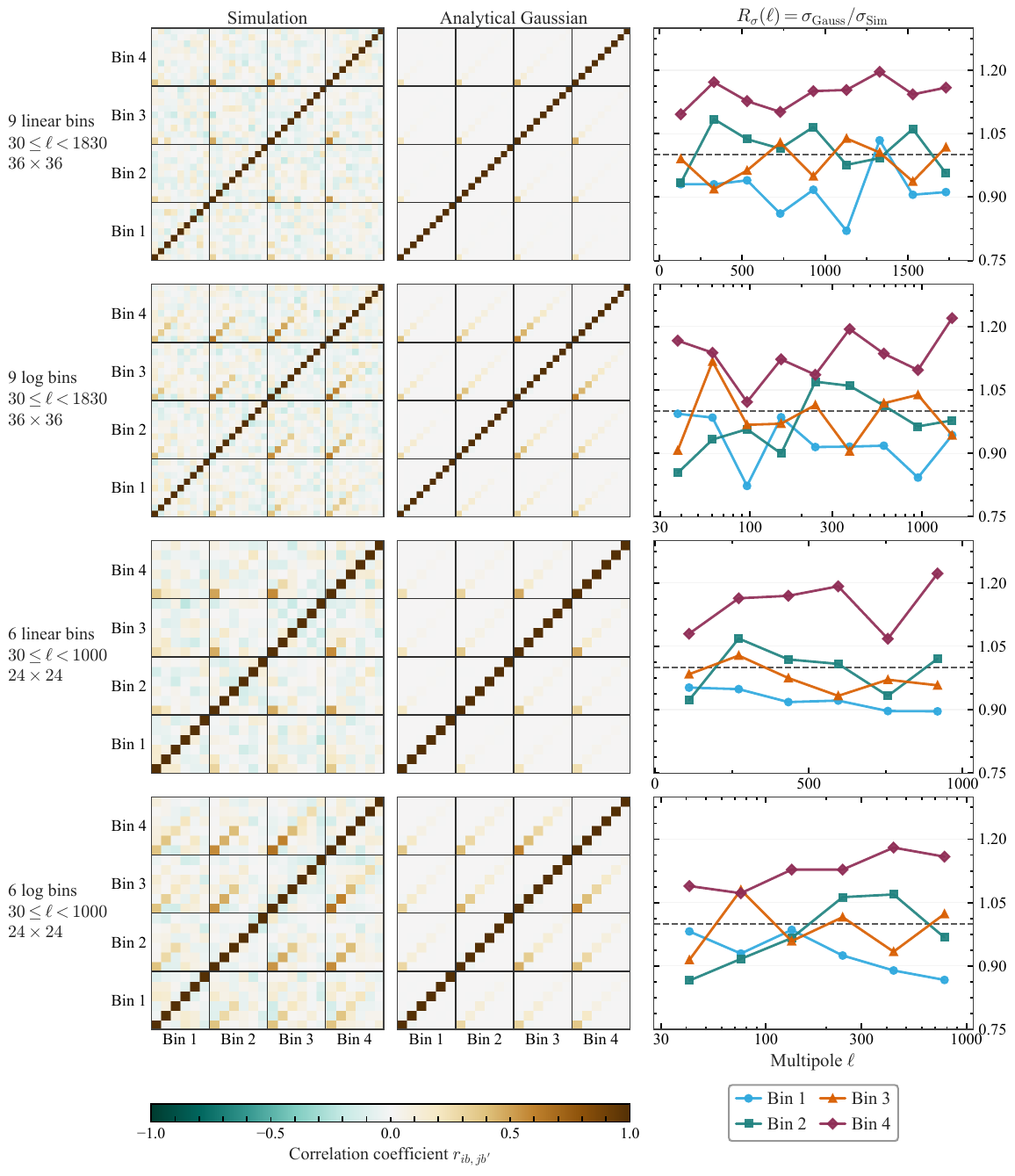}
    \caption{Tomographic bandpower correlations and error ratios. The common $\kappa_{\mathrm{CMB}}$ map and shared foreground structure correlate the source bins at $\ell=\ell'$. Differences between the mock and analytical correlations across distinct bands are consistent with sampling noise in the mock covariance. The Gaussian-to-mock error ratio rises overall from Bin~1 to Bin~4, primarily because a smaller \textsc{METACALIBRATION} response $\bar R_i$ increases the calibrated shape dispersion, while the mocks use a fixed dispersion.}
    \label{fig:covariance_comparison}
\end{figure*}

We compare the tomographic covariance estimates using the normalized correlations $r^X$ between bandpowers and the ratio $R_\sigma$ of their marginal errors. Both diagnostics use the covariance estimates before applying the Hartlap correction to the simulation precision matrix in Equation~\eqref{eq:hartlap}. We define
\begin{equation}
\begin{split}
 r^{X}_{ib,jb'} &=
 \frac{\Sigma^{X}_{ib,jb'}}
 {\sqrt{\Sigma^{X}_{ib,ib}\Sigma^{X}_{jb',jb'}}},
 \qquad X\in\{\mathrm{Sim},\mathrm{Gauss}\},\\
 R_{\sigma,ib} &=
 \sqrt{\frac{\Sigma^{\mathrm{Gauss}}_{ib,ib}}
 {\widehat\Sigma^{\mathrm{Sim}}_{ib,ib}}},
\end{split}
\label{eq:covariance_diagnostics}
\end{equation}
where $i,j$ index the source-redshift bins and $b,b'$ index the multipole bands (Figure~\ref{fig:covariance_comparison}).

All tomographic spectra use the same $\kappa_{\mathrm{CMB}}$ map, and foreground structures can lens galaxies in several source bins. In Equation~\eqref{eq:gcov}, the total $\kappa_{\mathrm{CMB}}$ power multiplies the galaxy covariance, and the product $C_\ell^{ci}C_\ell^{cj}$ accounts for the shared lensing signal in the two cross-spectra. Both terms couple equal multipoles ($\ell=\ell^{\prime}$) in the full-sky Gaussian limit. At high multipoles, independent shape noise increases the marginal variances and reduces the normalized correlations. The correlations therefore become stronger on average when logarithmic bins and a lower upper cut give greater weight to low multipoles, where shared signal variance accounts for a larger fraction of the total.

Survey windows mix multipoles, but the analytical covariance predicts weak correlations between distinct bands even with the narrower logarithmic bins. For weakly correlated pairs, the finite mock sample gives an expected Wishart scatter of $(N_s-1)^{-1/2}\simeq0.071$. The differences between the mock and analytical correlations across distinct bands are consistent with this scatter. Differences within the same band can also reflect the mock input spectra, the iNKA window approximation, or connected non-Gaussian covariance.

The iNKA calculation uses the data auto-spectra and thus includes the redshift dependence of the calibrated shape noise. Dividing the measured ellipticities by the smaller mean \textsc{METACALIBRATION} response $\bar R_i$ at higher redshift raises the calibrated dispersion from $\sigma_{e,1}\simeq0.243$ to $\sigma_{e,4}\simeq0.301$ \citep{Gatti2021,AKRA3}. The mocks use $\sigma_e=0.26$ in every bin, so $R_\sigma=\sigma_{\mathrm{Gauss}}/\sigma_{\mathrm{Sim}}$ increases overall from $\simeq0.92$ in Bin~1 to $\simeq1.14$ in Bin~4 (with a slight dip from Bin~2 to Bin~3). The Hartlap factor multiplies the inverse simulation covariance, which is equivalent in the Gaussian likelihood to increasing its errors by $1/\sqrt{\alpha}$. After this rescaling, the Gaussian errors remain slightly larger in Bin~4 ($R_\sigma\simeq1.14$ compared with $1/\sqrt{\alpha}\simeq1.11$ jointly), while the Gaussian likelihood gives greater relative weight to the lower-redshift bins. Because Bin~4 dominates the joint signal and favors a higher amplitude, this combination modestly widens $\sigma(A_{\mathrm{cross}})$ and lowers the best-fit amplitude, explaining the smaller fixed-IA significance under the Gaussian covariance ($15.9\sigma$ vs.\ $17.1\sigma$ in Section~\ref{sec:across}). The joint refit in Section~\ref{sec:cov_tests} measures the corresponding effect on $S_8$ while retaining the full inter-bin covariance.

\bibliographystyle{apsrev4-2}
\bibliography{DESY3_ACTDR6_AKRA_Manuscript1}

\end{document}